\documentclass{aa} 
\usepackage[utf8]{inputenc}
\usepackage[T1]{fontenc}

\usepackage{enumitem}
\usepackage{amsmath}
\usepackage{comment}
\usepackage{afterpage}
\usepackage{xcolor}
\usepackage{pifont}

\usepackage{bm}
\usepackage{tabularx}
\usepackage{booktabs}
\usepackage{array}
\usepackage{longtable}

\usepackage{graphicx}
\usepackage{multirow} 
\usepackage{amssymb}
\usepackage{color}
\usepackage[switch]{lineno}
\usepackage{url}

\usepackage[normalem]{ulem}

\usepackage{setspace}

\newcommand\U[1]{{\,\rm #1}}

\newcommand\rs[1]{_\mathrm{#1}}

\newcommand{\cmark}{\ding{51}}%
\newcommand{\xmark}{\ding{55}}%

\newcommand\Edot{\dot E}

\renewcommand{\arraystretch}{1.5}
\newcommand\rl{r_{39}}

\newcommand\tauICS{\tau_{\mathrm{\,ICS}}}
\newcommand\tage{t_{\mathrm{age}}}
\newcommand\vpsr{V_{\mathrm{PSR}}}

\newcommand\Rstar{R^{*}}
\newcommand\Eemin{E_{e,\mathrm{min}}}

\newcommand\Emin{\dot{E}_{\mathrm{min}}}

\newcommand\BO[1]{{\color{black}#1}}

\usepackage{natbib,twoopt}
\usepackage[breaklinks=true]{hyperref} 
\bibpunct{(}{)}{;}{a}{}{,}             
\makeatletter
  \newcommandtwoopt{\citeads}[3][][]{\href{http://adsabs.harvard.edu/abs/#3}%
    {\def\hyper@linkstart##1##2{}%
     \let\hyper@linkend\@empty\citealp[#1][#2]{#3}}}
  \newcommandtwoopt{\citepads}[3][][]{\href{http://adsabs.harvard.edu/abs/#3}%
    {\def\hyper@linkstart##1##2{}%
     \let\hyper@linkend\@empty\citep[#1][#2]{#3}}}
  \newcommandtwoopt{\citetads}[3][][]{\href{http://adsabs.harvard.edu/abs/#3}%
    {\def\hyper@linkstart##1##2{}%
     \let\hyper@linkend\@empty\citet[#1][#2]{#3}}}
  \newcommandtwoopt{\citeyearads}[3][][]%
    {\href{http://adsabs.harvard.edu/abs/#3}
    {\def\hyper@linkstart##1##2{}%
     \let\hyper@linkend\@empty\citeyear[#1][#2]{#3}}}
\makeatother

\title{Pulsars associated with LHAASO sources}
\titlerunning{PSRs associated with LHAASO sources}
\authorrunning{B.Olmi et al.}

\author{Barbara Olmi\inst{1}, Rino Bandiera\inst{1},  Elena Amato\inst{1}, Giada Peron\inst{1}}
\institute{INAF - Osservatorio Astrofisico di Arcetri, Largo E. Fermi 5, I-50125 Firenze, Italy
}

\abstract{
The first LHAASO catalog revealed 90 $\gamma$-ray sources emitting in the multi-TeV domain, with more than half detected above 100 TeV. The origin of these ultra-high-energy emitters remains largely unknown. However, a simple spatial inspection of their surroundings often reveals the presence of one or more pulsars. From a theoretical standpoint, highly energetic pulsars are capable of powering most of the sources detected at PeV energies to date, raising the possibility that pulsars may account for a large fraction (if not all) of the Galactic ultra-high-energy $\gamma$-ray population.

In this work, we test this scenario through a comprehensive statistical investigation of the counterparts of multi-TeV LHAASO sources. We search for associations in both the ATNF pulsar catalog and the {\it Fermi}-LAT catalog of GeV sources. We find that more than half of the LHAASO sources show a significant association with a pulsar, while only a small number are significantly associated with a different class of objects (microquasars).

To further assess the pulsar origin hypothesis, we extend our analysis to large samples of Galactic mock pulsar populations, exploring whether the LHAASO sources with no identified counterpart could be powered by yet-undetected pulsars. Our results support the scenario in which pulsars and their nebulae represent the dominant source population in the Galactic ultra-high-energy $\gamma$-ray sky.
}

\begin{document}
%
\maketitle
\nolinenumbers
\thispagestyle{empty}
\section{Introduction}
In recent years, the Large High Altitute Air Shower Observatory (LHAASO) has detected an unforeseen number of extreme $\gamma$-ray sources in the Galaxy. The first LHAASO catalog \citep[][LCAT24 hereafter]{LHAASOCat:2024} reports a total of 90 extended (less than $2^\circ)$ sources with high significance ($>5\sigma$), with 32 new detections above 1 TeV, of which 7 without any lower energy counterpart.
Together with the previous discovery of 12 $\gamma$-ray sources with a spectrum extending up to $\sim$1 PeV ($10^{15}$ eV), the so called PeVatrons \citep{Cao_12sources:2021}, this clearly indicates the existence and abundance of extreme particle accelerators in the Galaxy.

Photons in the UHE range provide us with a most direct estimate of the energy of the emitting particle. The most likely emission processes at these energies are Inverse Compton Scattering (ICS) of leptons against the Cosmic Microwave Background (CMB) or hadronic processes such as inelastic p-p collisions or photo-pion production, with the latter requiring an intense UV or X-ray photon field. If the emission is hadronic, the parent proton energy is $E_p\approx 10 E_\gamma$, while if the emission is leptonic, for $E_\gamma\gtrsim30$ TeV, an excellent approximation of the parent electron energy is $E_e \approx 2.15[E_\gamma/(1\, \mathrm{PeV})]^{0.77}\,\mathrm{PeV}$ \citep{Cao_petaCrab:2021}. Therefore, in both scenarios, the source must be able to accelerate particles (protons or leptons) up to PeV energies.

Theoretically, several different candidates have been invoked, among which pulsar wind nebulae (PWNe), supernova remnants (SNRs), young massive stellar clusters (YMSCs) and microquasars \citep{deona_NatAs:2024}.
However, identification of the source is usually not easy: the angular resolution of LHAASO is limited \citep[$\gtrsim 0.2^\circ$][]{Cao_LHAASO:2019}, and the error box is generally large enough to include a number of potential sources, especially pulsars.

As far as LHAASO's first results were concerned \citep{Cao_12sources:2021}, interesting constraints on the possible associations resulted from the maximum energy of the detected photons from the different regions. This directly sets a lower limit on the electric potential available at the acceleration site, which at PeV energies effectively limits the classes of potential sources. However, while the only unequivocally identified source was the Crab Nebula, \BO{the most famous and best observed PWN,
detected} up to 1.4 PeV \citep{Cao_petaCrab:2021}, 10 out of the 12 PeV sources initially detected by LHAASO were found to be  potentially powered by a pulsar \citep{deona:2022}. Very interesting, in terms of pulsar and PWN physics, is the fact that these associations, if confirmed, point to these systems as extreme accelerators, namely accelerators working close to the theoretical limit in terms of acceleration rate and maximum achievable energy \citep[see e.g.][]{CrabGamma21,Olmi:2023}. On the other hand, supporting evidence toward such efficient acceleration in PWNe also comes from the detection of the misaligned X-ray tails protruding from a few evolved PWNe \citep{Dinsmore:2024}: these have been interpreted as synchrotron emission by particles escaping from the system, and their modeling hints again at extreme acceleration in the above mentioned sense, \BO{since the particles responsible for the observed emission must have energies close to the maximum electric potential in the system -- the pulsar potential drop} \citep{Bandiera:2008,Olmi_Bucciantini:2019c, Olmi:2024}.

In the first LHAASO catalog \citep{LHAASOCat:2024}, among the 90 detections, 75 were found in the $>25$ TeV band based on data collected by  the Kilometer Square Array (KM2A), with 43 showing emission above 100 TeV. Out of the 90 sources in catalog, in 35 cases (33 from the KM2A catalog) an energetic pulsar has been found in spatial coincidence with the LHAASO source, making the association at least plausible.
%
%

In this paper we investigate the 
\BO{fraction of 
sources in the first LHAASO catalog (LCAT24, hereafter)
powered by a pulsar}. We compare with recent catalogs for pulsars and $\gamma$-ray sources, searching for statistical associations.
In addition, to account for possible associations with undetected pulsars, we perform a series of Monte Carlo simulations of the Galactic pulsar population.

The statistical method used to accept (or discard) the association between a pulsar (real or synthetic) and a LHAASO source is discussed in the following Section \ref{sec:method}. 
In Section \ref{sec:Res_assoc}, we present the associations with known pulsars from the ATNF catalog. We discuss the statistical properties of these associations and explore the magnetic properties of the extended sources inferred from these connections. Finally, we highlight peculiar cases where otherwise bright pulsars lack LHAASO counterparts.
Additionally, we examine the physical scenarios that might justify the use of larger acceptance radii for candidate associations.

In Section \ref{sec:synthetic}, we investigate the \BO{fraction of 
LHAASO sources 
associated with pulsars}, accounting for cases where the pulsar itself remains undetected (e.g., due to unfavorable viewing geometry, high dispersion measure, or a low $\gamma$-ray flux).
To this end, we evaluate candidate associations using mock pulsars drawn from simulated Galactic populations.

In Section \ref{sec:assoc_Fermi}, we repeat a statistical analysis similar to the one presented in Section \ref{sec:Res_assoc} on the entire catalog of $\gamma$-ray sources from the {\it Fermi}-LAT collaboration \citep{Ballet:2023}, to search for associations with undetected pulsars or sources of a different nature.

Finally, our conclusions are presented in Section \ref{sec:discussion}.

\section{Strategy for statistical associations}\label{sec:method}
In this section, we outline the strategy adopted to identify the pulsars most likely associated with LHAASO sources. We largely follow the methodology outlined in LCAT24, but introduce modifications that designed to  improve the accuracy in estimating the probability of random association.

Our analysis was limited to KM2A sources, detected at energies $> 25$ TeV, while we excluded the 15 sources detected only by the Water Cherenkov Detector Array (WCDA). The reason for this choice is twofold.
While WCDA sources have larger extensions, the error on their position (an important parameter for finding associations) is also larger. In addition, the \BO{photon} energy threshold of WCDA is about 10 times lower than that of KM2A. \BO{As we will discuss in the following section, this implies a threshold  on the pulsar spin-down luminosity about a factor of 30 lower (see next section and Eq.~\ref{eq:mpd} in particular)}, resulting in a number of candidate sources a factor $\sim 2$ larger, with a corresponding increase in source confusion and worsening of the statistical significance of the associations.

\subsection{Minimum energetic requirements}
\label{sec:MinEneegyReq}
We based our analysis on the pulsar population from the ATNF catalog\footnote{\BO{The ATNF catalog is a comprehensive database of all published pulsars, maintained by the pulsar group of the \emph{Australia Telescope National Facility}, running several radio facilities. For this study we used }version 2.7.0, downloadable from: \url{www.atnf.csiro.au/research/pulsar/psrcat/}}, which contains 4351 sources.
Among them, those with a known, positive spin-down luminosity ($\dot{E}$), are 2800.
As already stated in the introduction, the emission of photons at energy $E_{\gamma}\geq25$ TeV through ICS on the CMB, requires leptons with a minimum energy\BO{:
\begin{equation}\label{eq:Eemin}
    E_{e,\mathrm{min}}\gtrsim 2.15 \left(\frac{E_\gamma}{1\, \mathrm{PeV}}\right)^{0.77}\simeq 125\,\rm{TeV}\,,
\end{equation}
that increases to $E_{e,\mathrm{min}}\gtrsim 365$ TeV for photons above 100 TeV.}
This minimum electron energy requirement translates into a lower limit on the spin-down power of the pulsar \BO{($\dot{E}$), as follows.
The maximum energy to which an electron can be accelerated in a pulsar-powered system can be computed as \citep[see][]{deona:2022}:
\begin{equation}\label{eq:eemax}
  E_\mathrm{e,\,max}=e\eta_e\eta_B^{1/2}\sqrt\frac{\dot{E}}{c}
  \simeq \eta_e\ \!\!\eta_B^{1/2} \!\left(\frac{\dot{E}}{{10^{36}\,\mathrm{erg\,s}^{-1}}}\right)^{1/2} \!\!{\rm PeV}\,,  
\end{equation}
where $\eta_e$ is the ratio between the electric and magnetic field strength, while $\eta_B$ represents the fraction of pulsar wind energy flux transformed into magnetic energy. 
Both are bound to be smaller than unity.
How this energy varies in the presence of radiative losses will be discussed in Sec.~\ref{sec:missing}.
Eq.~\ref{eq:eemax} translates into the theoretical maximum achievable energy in the limit $\eta_e=\eta_B=1$, meaning that the entire potential drop of the pulsar ($\Phi_E\sim(\dot{E}/c)^{1/2}$) is converted into acceleration through the pulsar electric field.
Therefore, the minimum electron energy requirement, as inferred from the presence of $\gamma-$ray photons of a certain energy, translates into a lower limit on the spin-down power of the pulsar, as:
\begin{equation}\label{eq:mpd}
    \Emin = c \,\left(\, \frac{E_{e,\mathrm{min}}}{e} \right)^{\!\!2}.
\end{equation}
This means that a pulsar with $\Edot<\Emin$ would not be able to accelerate leptons above the energy threshold for the production of the observed photons via ICS on the CMB.}
This limit translates in $\Emin\simeq 5.3\times 10^{33}\,\mathrm{erg/s}$ to have emission in the KM2A band, while UHE emission (>100 TeV) is only possible above $\dot{E}_\mathrm{min}^\mathrm{100TeV}\simeq 4.4\times 10^{34}\,\mathrm{erg/s}$.
In the following, we will make use of $\Emin$  as a threshold for the candidate pulsars. 
This reduces the pulsar sample to 639 (292 with $\dot{E}\geq\dot{E}_\mathrm{min}^\mathrm{100TeV}$) objects.
By considering only those pulsars located inside the field of view (FoV) of LHAASO, i.e.\ with declination $-20^\circ \leq \mathrm{\,DEC\,}\leq 80^\circ$, the number of sources decreases to 326 (129).
It is worth noticing that 60 of these are $\gamma$-ray pulsars (38 detected exclusively in the gamma-ray band). These are younger, on average, than radio pulsars and their emission is less affected by beaming. 
Thus their high fraction in this sample, selected by imposing a luminosity threshold, is not surprising.

\subsection{Association criteria}\label{sub:Rinos_assoc}
In order for a sufficiently energetic pulsar to be associated with a LHAASO source, the main criterion is that the two are close enough that chance alignments are unlikely.

Assuming a Poisson distribution of background pulsars, the probability of finding none within a distance $\theta$ from the LHAASO source is $\exp(-\theta^2/\theta_0^2)$, with $\theta_0=[\pi \rho]^{-1/2}$, where $\rho$ is the local density of \textit{suitable} pulsars. Therefore, the probability of a chance association with a pulsar, $P_c$, is:
\begin{equation}
    P_c(\theta) = 1-e^{-\theta^2/\theta_0^2}.
    \label{eq:probdefinition}
\end{equation}

In LCAT24 the collaboration looks for
pulsars within $0.5^\circ$ from the source and for each of them computes the density $\rho(\dot E)$ of pulsars with $\dot E \geq \dot E_c$ (where $\dot E_c$ is the energy loss rate of the candidate) within an interval of galactic latitude $\left|b-b_c\right|<2.5^\circ$ and longitude $\left|l-l_c\right|<10^\circ$. An association is established if $\rho(\dot E)$ leads to estimate $P_c(\theta)\leq0.01$ in Eq.~\ref{eq:probdefinition}. 
This approach assumes that the source size and uncertainty on its position are both negligible and do not substantially affect the determination of $\theta$. 

Here we use similar basic assumptions to determine associations: we search for candidates in a region of $0.5^\circ$ around each LHAASO source, calculating the local density of pulsars in the same rectangle with Galactic latitude $|b-b_c|<2.5^\circ$ and longitude $|l-l_c|<10^\circ$. Here $l_c$ and $b_c$ are the coordinates of the LHAASO source, instead of those of the closest candidate pulsar: this choice differs only slightly from that of LCAT24, with no significant effect on the results. An association is then claimed if $P_c(\theta)\leq 0.01$.
As will be explained and motivated in the next subsection, the main difference between our method and that of LCAT24 lies rather in the way local density is estimated.

\begin{figure}
\centering
\includegraphics[width=.45\textwidth]{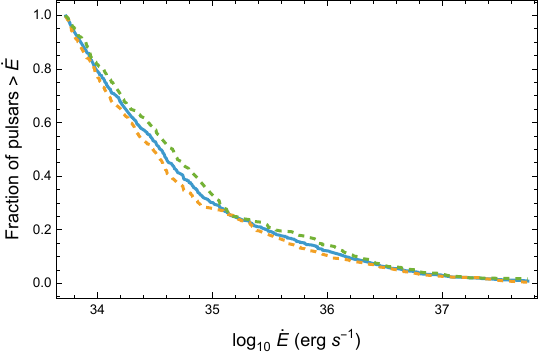}\,
\caption{Cumulative distribution of $\Edot$, normalized to $\Edot=\Edot\rs{min}$. For the solid blue line we used pulsars across the entire sky. For comparison, the dashed curves show the cumulative distributions obtained using pulsars with galactic longitude $<180^\circ$ (orange curve) and $>180^\circ$ (green curve), respectively.
}
\label{fig:cumulin2sectors}	
\end{figure}
\subsection{Local density estimation}
Eq.~\ref{eq:probdefinition} assumes that the average number of pulsars in the region of interest is known with good accuracy. This number is generally different from that of observed pulsars.
When the average number of pulsars is known, the probabilities of observing one or more pulsars are well-defined, as shown by the Poisson statistical formulae.
The reverse, however, is not so simple, and, above all, it cannot be evaluated unambiguously.
For this reason it is necessary to take into account Bayesian arguments, which imply a basic hypothesis (a ``prior'', in Bayesian terminology).
In Appendix~\ref{app:reversePoisson} we adopt two Bayesian approaches, with two different priors: 1. Jeffreys prior; 2. Uniform prior.
While they give slightly different quantitative results, their qualitative results are consistent: in most cases, the uncertainty on the ``true'' average is substantial (see Table~B.1). The largest uncertainty is for small counts; for instance, in the case of just one count, according to Jeffreys prior the real density can span from 0.42 to 2.59, while Uniform prior gives a range from 0.71 to 3.30. 
The uncertainty remains consistent also at larger counts: for instance, in the case of 8 counts both priors lead to a factor 2 in the uncertainty of the mean density. 
According to Eq.~\ref{eq:probdefinition}, this translates into an uncertainty on the probability.

\BO{The method adopted in LCAT24 -- namely, selecting only pulsars with $\dot{E} \geq \dot{E}_c$ -- typically results in very small sample sizes. Out of the 32 KM2A source associations reported in LCAT24, 10 fields contain only a single pulsar (the candidate itself), and another 7 contain only two pulsars. Such low counts lead to large statistical uncertainties in the estimation of the local pulsar density.}

In addition, in all cases leading to a rather reliable association ($P_c\leq0.01$), for consistency the candidate should not be also counted as a background pulsar. Otherwise, the number of background pulsars in the $20^\circ\times5^\circ$ field would be overestimated, therefore overestimating the local density, and hence the probability of chance association. As a result, the risk of missing some associations is increased.

The alternative method we will describe here is intended to cure, at least partially, both drawbacks.
We first derive a distribution of pulsars in $\Edot$, using the entire sample of pulsars with $\Edot\geq\Edot\rs{min}$. Then, for each field, we use all the pulsars above that threshold to estimate their spatial density, and only afterwards we multiply that density by the factor of those with a rotational power above that of the candidate pulsar.

This approach relies on the assumption that the $\Edot$ distribution of the pulsars in the catalog is almost independent of the position in the sky.
In order to quantify the error introduced by our assumption, we have performed the following test: we have compared the cumulative distributions of $\dot E$ generated using the pulsars with $l<180^\circ$ and those with $l>180^\circ$ (see Fig.~\ref{fig:cumulin2sectors}). From the analysis of the distribution of the differences between the two partial cumulatives and the global one, we have estimated that the effect of the assumption of a spatially constant distribution in $\Edot$ introduces a RMS uncertainty on the density $\sim10\%$, namely much smaller than the uncertainty due to small counts.

Table~\ref{tab:assoc} reports the results of our search for associations.
A detailed discussion and comparison of individual cases will be presented in the next section. Here we simply say that with the present estimates of the local densities the chance probabilities may in some cases be very different from those in LCAT24, even by one order of magnitude. 
On the other hand, the list of associations discovered here is not so different from that in LCAT24; the last column in Table~\ref{tab:assoc} shows which associations correspond and which do not. The reason of such large number of correspondences is explained by the fact that many associations are in poorly populated areas, and can be then identified whatever statistical approach is chosen; while most of the new discoveries are in more populated areas, with numbers of field pulsars around 50 or more, according to our selection criteria (see the third columns of Table~\ref{tab:assoc}).
The counts are usually large, and the cases with very few pulsars are rare; for  instance, the cases with only one pulsar in the window are reduced to 3 (LHAASO sources with ids.\ 2, 15 and 19); nevertheless they all occur in regions so poorly populated that the association is rather robust.
By reducing the number of cases with a small number of pulsars in the field, we also minimize the importance of the choice of whether or not to include the associated candidate pulsar among those used to estimate the local density.

\subsection{Broadening the requirements for association}
Here, we investigate how relaxing our constraints on the minimum pulsar luminosity ($\Edot\geq\Edot\rs{min}$) and the LHAASO source--pulsar separation ($<0.5^\circ$) affects the association. Relaxing these two conditions is physically motivated. Regarding the former, a pulsar might presently exhibit $\Edot<\Edot\rs{min}$, yet have exceeded this limit in the recent past, specifically, within a timescale shorter than the electron survival time against ICS. Allowing for a larger source--pulsar separation takes into account the possibility that electrons may diffuse significantly far from their production site (the effects of diffusion are discussed later). Throughout this analysis, however, we strictly maintain the chance probability requirement, invoking an association only if $P_c\leq0.01$. This condition is indeed highly restrictive: accepting lower $\Edot$ values increases the number of eligible field pulsars, while adopting larger search radii expands the covered area. Both factors inevitably contribute to increasing the mean number of background pulsars, namely of pulsars to be considered in computing $P_c$.
In fact, doing so, we found only one case (1LHAASO J1837$-$0656u and PSR~J1937$-$0653) with $\Edot<\Edot\rs{min}$; but it has an extremely low luminosity ($\Edot=4.4\times10^{30}\,{\rm erg\,s^{-1}}$) and such a long spin-down time ($\tau_{\rm SD}=3.9\times10^{7}\,{\rm yr}$) than one can exclude that electrons emitting in the KM2A band have been recently produced.
On the other hand, we found only 3 cases with a separation slightly larger than $0.5^\circ$, and anyway lower than $1^\circ$.
When searching for possible additional associations in this manner, we exclude all instances in which the pulsar is already linked to another LHAASO source with a lower chance probability.

\begin{figure*}[!ht]
\centering
\includegraphics[width=.98\textwidth]{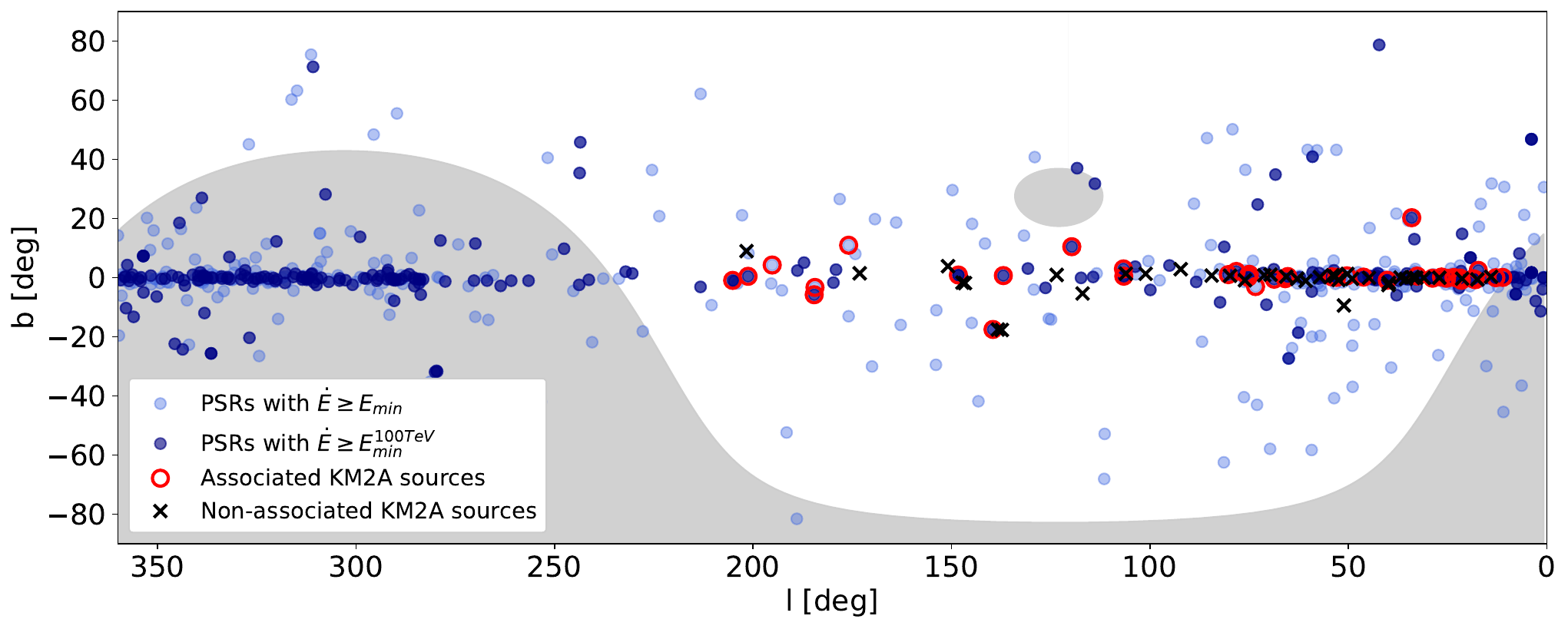}
\caption{Position in the whole Galaxy of the ATNF pulsars, limited to those having $\Edot\geq\,\Emin$ (light blue dots) and $\Edot\geq \Emin^{100\mathrm{TeV}}$ (blue dots). The gray shaded areas mark the regions outside the LHAASO FoV. 
Associations with a KM2A source are shown with a red circle around the pulsar while positions of LHAASO sources for which we cannot determine an associations
are shown with a black cross symbol.  }
\label{fig:galaxy_pos_lhaaso}	
\end{figure*}
\begin{figure}
\centering
\includegraphics[width=.45\textwidth]{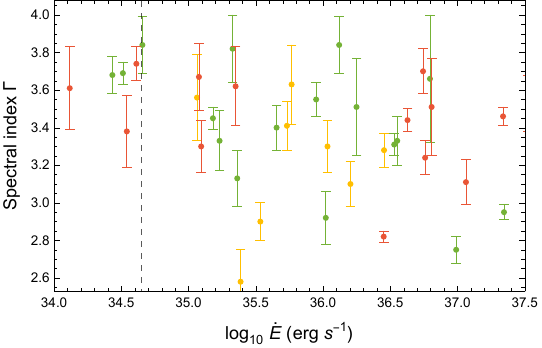}
\caption{Distribution of the $\gamma$-ray spectral index $\Gamma$, measured by LHAASO, as a function of the $\Edot$ of the associated pulsar. The colors of the error bars indicate the probability of random association: green for $\log_{10}P_c<-3.0$, yellow for $-3.0\leq\log_{10}P_c<-2.5$, red for $-2.5\leq\log_{10}P_c<-2.0$. The vertical dashed line corresponds to $\dot{E}_\mathrm{min}^\mathrm{100TeV}\simeq 4.4\times 10^{34}\,\mathrm{erg/s}$, the theoretically minimum pulsar spin-down power to produce photons above 100~TeV.
Note that, at lower $\Edot$ values, there is some tendency to exhibit softer spectra (see the main text).}
\label{fig:TrendinGamma}	
\end{figure}
\begin{figure}
\centering
\includegraphics[width=.45\textwidth]{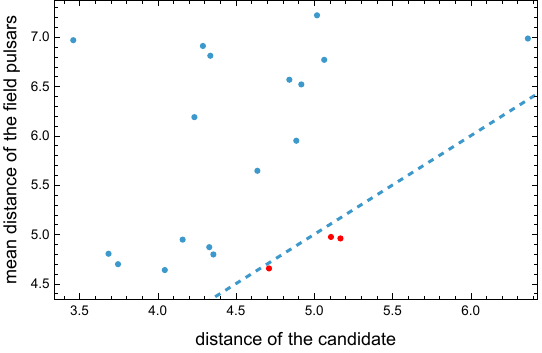}
\caption{Comparison of the distance of the associated pulsar with the mean of the distances of the field pulsars (in kpc). For this figure, we have selected all cases (20 in total) in which the candidate has a known distance, and in which at least 10 field pulsars have a known distance as well. It is apparent that, in general, the distance of the associated pulsar is lower than the mean distance of the field pulsars. The only three cases in which it is larger are plotted in red.}
\label{fig:comparedistances}	
\end{figure}
\section{Associations with ATNF pulsars}
\label{sec:Res_assoc}
In this section we discuss the results of our statistical analysis
and some physical properties of the cited associations between pulsars and LHAASO KM2A sources.
%
\subsection{Results}
We identified 38 associations between a LHAASO KM2A source and a pulsar from the ATNF catalog. 
The complete list is given in Table~\ref{tab:assoc},
where we also give some useful parameters, among which the source extension from LCAT24, $\rl$, defined as the radius corresponding to the 39\% of the source flux.
More than half of the associations (22) are with $\gamma$-ray pulsars detected by Fermi.

Of our 38 associations, 3 (ids. 29, 51 and 63) have a separation slightly larger than the search radius (though $<1^\circ$) but a low probability of chance coincidence, and thus we consider them as firm associations.
Additionally, in one case we found a pulsar possibly associated with an extended source (id. 19), with a separation of $0.86^\circ$, but well included within the source extension ($r_{39}=1.88^\circ$). Since the probability of chance coincidence is slightly higher than the acceptance value, we do not consider this as a firm association. However, we think that this case is worth mentioning, especially because the pulsar was recently associated with SNR CTB 87 \citep{Liu:2024}.

We confirm 30 out of the 32 associations found in LCAT24. For the missing two cases (ids. 43 and 61, marked in red italic font in Table~\ref{tab:assoc}), in LCAT24 they used the separation computed from WCDA data to determine an association, namely: $0.13^\circ$ instead of $0.31^\circ$ (KM2A) for source 43 and $0.25^\circ$ instead of $0.8^\circ$ (KM2A) for source 61. 
For consistency we have decided to always use the source position from KM2A data, taking also into consideration that the WCDA position is affected by a larger uncertainty and it is not generally coincident with the KM2A one; in our view this makes the association less reliable.
Nevertheless, using the separation computed from KM2A, the probability of association for source id. 43 is very close to the threshold ($\log_{10}(P_c)=-1.94$); being the angular separation between the pulsar and the center of the LHAASO source (0.31$^\circ$) smaller than the source extension ($r_{39}=0.5^\circ$) and the pulsar luminosity well above $\dot E_{\rm min}$ ($\dot{E}\simeq2.9\times 10^{36}$erg/s), we believe this association can be considered realistic.

Among the new associations we mention the following:
id.\ 23 with PSR J1813$-$1749, in a detected PWN; id.\ 28 that can be associated with PSR J1831$-$0952 (in a halo candidate) or to PSR J1831$-$0941 (in a PWN candidate); id.\ 30 with PSR J1833$-$0827; id.\ 34 with PSR J1844$-$0346, in a candidate PWN; id.\ 64 with PSR J2021$+$4026, in a PWN.
In all cases, the associated pulsar is in coincidence with an extended source detected at other wavelengths: a PWN, a SNR or a halo candidate. 
We believe that this strengthens the reliability of these new associations.
In the case of multiple possible associations with a given LHAASO source, for completeness, we have listed them all, but we always consider the pulsar with the lowest chance probability to be associated. Along the same line, in the case of a pulsar with multiple possible associations to different LHAASO sources, we prefer the one with the lowest chance probability among all.

A special case is 1LHAASO~J0359$+$5406 (id.\ 10), for which the LHAASO collaboration hypothesize the association with two candidate pulsars, meaning that the LHAASO source is a composition of multiple sources.
Another interesting case that is worth mentioning is that of 1LHAASO~J0216$+$4237u (id.\ 6), for which we found the same association by LCAT24 (PSR~J0248+4232).
This source is close to two other UHE point-like sources (1LHAASO~J0206$+$4302u and 1LHAASO~J0212$+$4254u) detected only by KM2A. The three have similar spectral shapes and for this reason they are believed to be physically connected, and may represewnt a single larger source with complex morphology \citep{LHAASOCat:2024}.

Finally, it is worth mentioning the case of  1LHAASO~J1959$+$1129u, discussed in LCAT24. For this point-like source, we once again  find no visible pulsar counterpart. 
Instead, it lieas in close proximity ($0.23^\circ$) to a low mass X-ray binary containing a black hole candidate (4U 1957+11). If confirmed, this would be one of the rare instances where an association with a pulsar can confidently ruled out.

In Fig.~\ref{fig:galaxy_pos_lhaaso} we show the sky positions of LHAASO sources -- distinguishing between those associated (red circles) and the unassociated ones (black crosses) -- along with the distribution of pulsars above the established luminosity thresholds.
It is rather evident that there is no particular trend in the spatial distribution of associated and non-associated sources; this leaves room for the possibility that the majority of the sources generating the $\gamma$-ray emission are of the same nature. 

\subsection{Some statistical properties of the associations}
\label{sub:properties_assoc}
Let us focus here on some statistical aspects of the associations derived with our strategy.
One aspect concerns the validity of the theoretical argument leading to the estimate of $\Edot\rs{min}$.
Along the lines of that argument, we expect an intermediate range of values for $\Edot$ in which the pulsars are marginally able to produce photons observable with KM2A. In these cases the spectra may show signs of a cutoff, which might show up in the catalog as softer spectra.
Fig.~\ref{fig:TrendinGamma} shows the relationship between the spectral index $\Gamma$ of the LHAASO source and the $\Edot$ of the associated pulsar. 
Inspection \textit{by-eye} suggests the lack of hard spectra at low values of $\Edot$. In order to assess this quantitatively, we performed a Kolmogorov-Smirnov test to compare the 6 sources with $\Edot<\dot{E}_\mathrm{min}^\mathrm{100TeV}$ (left of the vertical dashed line in the plot) with the rest of the population. The result of the test is that the probability that the two samples come from the same distribution in $\Gamma$ is 1.8\%: such value is not small enough to exclude beyond doubt that the two groups of sources belong to the same population, but it is a strong indication that this effect deserves to be studied in more detail, as soon as better data become available.

Another quantity worth analyzing in terms of its statistical distribution is the distance from Earth of the associated pulsars compared to the average distance of other pulsars within our $20^\circ\times5^\circ$ rectangular search window around each LHAASO source. We performed the analysis on all associated pulsars for which a distance estimate is available and at least 10 pulsars with known distance are found in the search window.
In 17 out of the 20 selected cases the distance of the candidate pulsar is smaller than the average for the pulsars in the field (see Fig.~\ref{fig:comparedistances}); while the chance probability of 17 or more such events out of 20, computed by using the formula for the cumulative binomial distribution function, is only 0.13\%. 
This confirms the idea that the distance distribution of the associations is determined by the properties of LHAASO sources and is not affected by a distance limitation for the detection of pulsars.

Especially when the LHAASO source is located in a particularly crowded region, more than one pulsar with luminosity above the threshold turns out to be a reasonable candidate. 
Having assumed $P_c=0.01$, one would have expected on average 1 or more spurious associations every 100 cases. However LHAASO KM2A contains only 75 sources and we find 6 cases of double association, 3 of which are associated with a lower chance probability to a different LHAASO source.
Using again the formula for the cumulative binomial distribution function, we derive a probability of 0.011\% for a random occurrence of such an event. 
This result is not surprising since the strategy used gives an approximation of the ``average'' density of field pulsars over a $5^\circ\times20^\circ$ window, while the actual density may vary also considerably across such a wide area. 
Unfortunately, no better alternative is currently available.

\begin{figure}
\includegraphics[width=.5\textwidth]{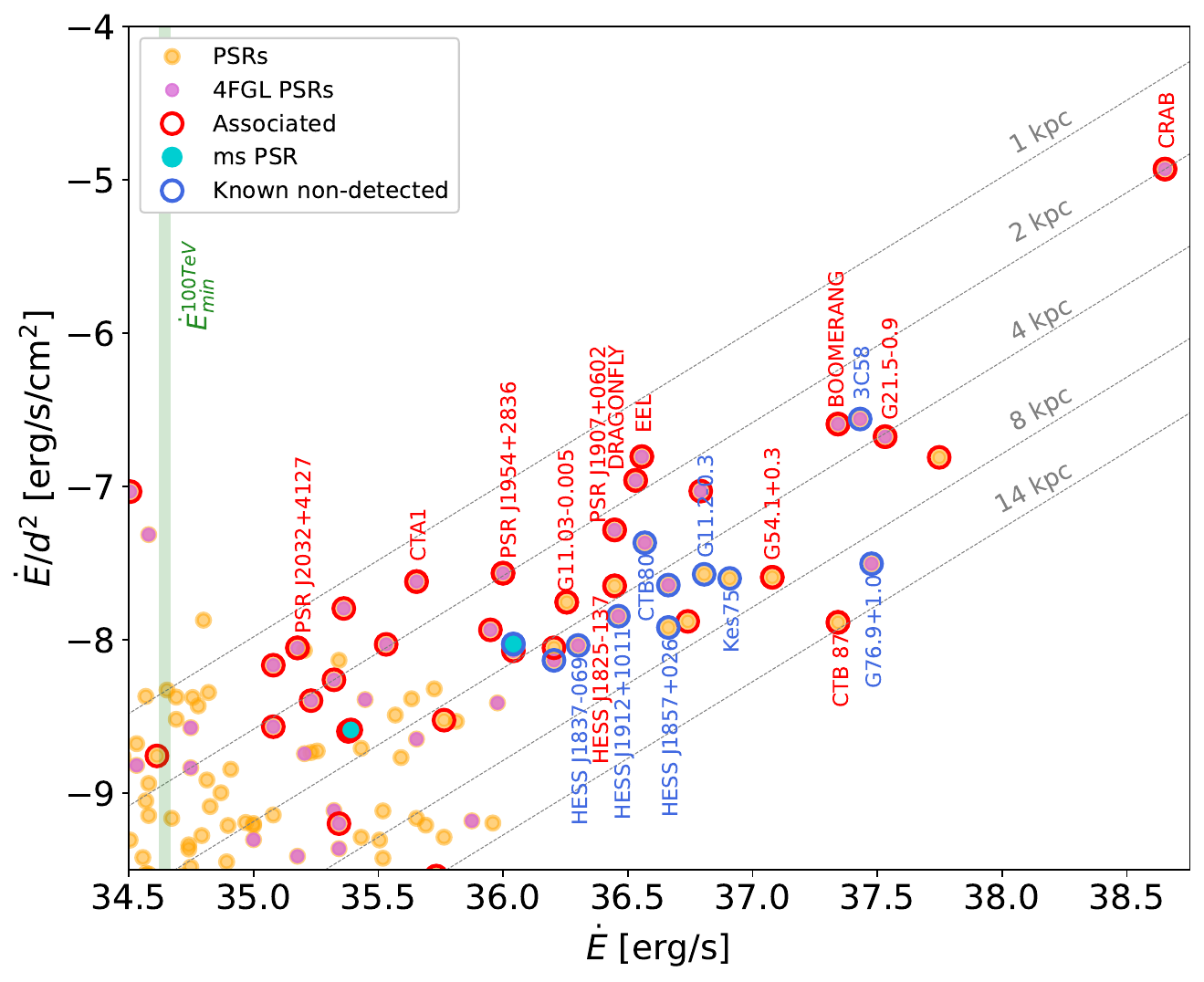}\\
\caption{Distribution of known pulsars (included in the LHAASO FoV) in the $\Edot-\Edot/d^2$ plane. The gamma ray ones from the 4FGL catalog \citep{Smith:2023} are in violet. The associations with LHAASO sources are marked with a red circle and, when possible, the name of the extended source (either a PWN, a SNR or a halo) associated with the PSR is reported. In three cases we report the name of the associated pulsar, since these are part of the 12 PeV sources discussed in \citet{Cao_12sources:2021}.
Blue circles indicate pulsars that, in spite of their large $\Edot$ and high $\Edot/d^2$, are not detected by LHAASO.
Most of them appear associated with a SNR or a PWN (of which, when possible, we report the name). Solid turquoise colored circles correspond to ms PSRs.
Dashed gray lines identify iso-distances at: 1-2-4-8-14~kpc. The light-green shaded vertical bar marks the position of the luminosity threshold $\Emin^{100\,\mathrm{TeV}}$. All these cases are discussed in the main text in Section \ref{sec:missing}.}
\label{fig:missing1}	
\end{figure}

\subsection{Missing detections?}
\label{sec:missing}
In Figure \ref{fig:missing1} we show the distribution of the candidate pulsars in the plane defined by the pulsar spin-down power $\Edot$ and the bolometric flux $\Edot/d^2$, with $d$ the pulsar distance. 
It is evident that most of the associations are with powerful, high flux pulsars. 
But there are also some missing detections that seem difficult to understand at first glance (blue circles).
Only in 3 of the cases of powerful and potentially high flux pulsars that are not detected by LHAASO the pulsar is isolated, namely they are not located inside a SNR: PSR J1828$-$1101, PSR J1935$+$2025, and the ms PSR J1939$+$2134, with an estimated age of 235 Myr. The latter non-detection might not be surprising, since we count only one instance of reliable association between a KM2A source and a ms PSR, so that these sources are likely not primary emitters in this energy range.

On the other hand, most of the missing powerful pulsars are embedded in a known SNR, in many cases also hosting a PWN. In two cases, CTB~80 and HESS~J1857$+$026, there is a WCDA source close to the pulsar, so that one can speculate of a connection between the two, even if the positions are not coincident. 
In all cases, except for CTB~80 and HESS J1912+1011, there are multi-wavelength models of the spectral energy distribution (SED) of the extended source associated with the pulsar (see e.g. \citealt{Straal:2023} for Kes~75; \citealt{Bucciantini:2011} and \citealt{Tanaka:2013} for 3C58; \citealt{Park:2025} for HESS~J1837-069;  \citealt{Eagle:2026} for HESS~J1857+026; \citealt{Tanaka:2013} for G11.2$-$0.3; \citealt{Martin:2014} for G76.9$+$1.0).

\begin{figure}
\centering
\includegraphics[width=.49\textwidth]{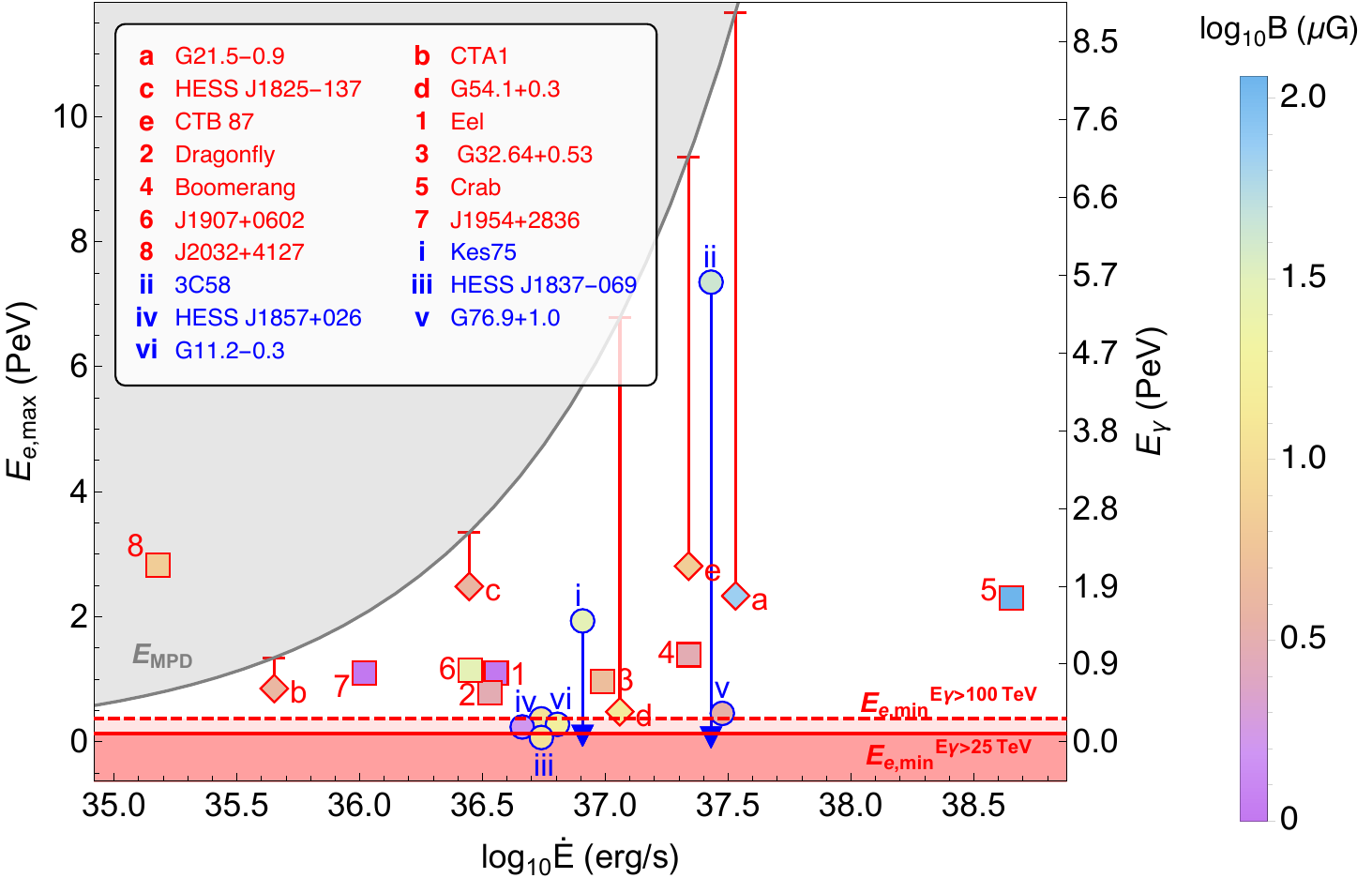}\\
\caption{The sources highlighted in Fig.~\ref{fig:missing1} are positioned in the plane defined by the pulsar bolometric luminosity (in logarithmic scale) and the maximum electron energy achievable in the system \BO{(or the corresponding photon energy, on the right axis). The maximum electron energy} is directly derived from LHAASO measurements when available \citep[][-- squares]{Cao_12sources:2021}, or determined as the minimum between $E_{\rm e,max}$ and $E_{\rm e, rad}$, as defined in Eq.~\ref{eq:eemax} and Eq.~\ref{eq:emaxrad}, respectively.
Here $\eta_B$ is derived from the SED fitting, while $\eta_e=1$ for both detected (diamonds) and non-detected (circles) sources. 
For the missing sources we also show where the source should be located in the plot to be below the detection threshold (blue arrow), \BO{both considering emission above 25 TeV (solid line) or 100 TeV (dashed line), with $E_{e, \,\mathrm{min}}\simeq 125 - 365\,$TeV respectively, }
as defined in Sec.~\ref{sec:MinEneegyReq}.
Each point is colored using the estimated value of the magnetic field as from SED models, while for PSR J1907$+$0602, PSR J1954$+$2836 and PSR J2032$+$4127 we report the upper limit estimate (30$\,\mu$G, 37$\,\mu$G and 7$\,\mu$G respectively) determined by \citep{deona:2022}, based on the measures discussed in \citet{Cao_12sources:2021}.
For HESS J1837-069 we report both models discussed in \cite{Park:2025} with two distinct points. \BO{The gray line represents the maximum theoretical energy ($E_\mathrm{MPD}$).  The vertical red lines show how the source position would shift if $\eta_B$ were increased from the SED-based estimate to unity.}}
\label{fig:maxEcfr}	
\end{figure}

In Fig.~\ref{fig:maxEcfr} we show the relation between the pulsar luminosity and the maximum particle energy achievable in the source, $E_\mathrm{e,\,max}$ \BO{from Eq.~\ref{eq:eemax}}, similarly to what done for the 12 sources of \citet{Cao_12sources:2021} in \citet{deona:2022}\footnote{Notice that in LCAT24 the 12 sources have been updated with different names and, in some cases, discovered to be more than one single source.}. 
%
The gray line in Fig.~\ref{fig:maxEcfr} corresponds to Eq.~\ref{eq:eemax} with $\eta_e=\eta_B=1$\BO{, namely to the theoretical limit connected with the pulsar maximum potential drop ($E_\mathrm{MPD}$).}

The different symbols in the Figure correspond to different sources, and the color filling corresponds to the estimated strength of the magnetic field in the source based on SED modeling. Sources for which the maximum energy of the detected photons is known \citep{Cao_12sources:2021} are represented by squares. In these cases, the source position in the plot corresponds to the electron energy needed to produce those photons by ICS on the CMB. 

While Eq.~\ref{eq:eemax} represents the absolute maximum energy a particle can achieve in the source in the absence of losses, in some of these sources the magnetic field is sufficiently high so that particle acceleration can be limited by losses, which set:
\begin{equation}
E_\mathrm{e,rad}\simeq 20\ \eta_e^{1/2}\ B_{-5}^{-1/2}\ {\rm PeV}\ .
    \label{eq:emaxrad}
\end{equation}
This is the case, for example, for the Crab Nebula.

In general, the actual maximum energy will be set by the minimum between $E_{\rm e,max}$ and $E_{\rm e,rad}$. The check is especially needed for sources with estimated fields in the $\sim 100~ \mu$G range. In fact, especially severe synchrotron losses could be at the origin of the surprising non-detection of some powerful sources. This is a possibility we explore in Fig.~\ref{fig:maxEcfr}, where diamonds and circles correspond instead to sources - detected and undetected by LHAASO, respectively - for which we have no information on the maximum photon energy, but we do have an estimate of the \BO{parameter $\eta_B$ from the spectral modeling. A caveat is that, in these cases, we rely on one-zone models to estimate $\eta_B$ (see e.g. \citealt{Torres:2014}). Therefore, on the one hand, there is no possibility to distinguish between the magnetic field in the acceleration and in the emission region, and, in addition, $\eta_B$ is likely underestimated (e.g. \citealt{Amato:2019}).}
In these cases, the source position in the plot corresponds to fixing $\eta_B$ 
and setting $\eta_e=1$. \BO{Vertical red lines connect each data point to the upper limit at $E_\mathrm{MPD}$, indicating the potential shift for higher values of $\eta_B$.}   

In particular the values we assume for $\eta_B$\footnote{Corresponding to an average magnetic field of (sources in the same order): $B=30\,\mu$G; $B=43\,\mu$G; $B=38-11\,\mu$G; $B=1.6-0.4\,\mu$G; $B=17\,\mu$G; $B=3.5\,\mu$G; $B=41\,\mu$G; $B=71\,\mu$G; $B=14\,\mu$G; $B=4\,\mu$G and $B=7\,\mu$G.} are: $0.115$ for Kes~75 \citep{Straal:2023}; $0.5$ for 3C58 \citep{Bucciantini:2011, Tanaka:2013}; $0.006-0.0002$ for HESS J1837$-$069 \citep{Park:2025}; $0.00175-0.003$ for HESS J1857$+$026 \citep{Eagle:2026}; $0.003$ G11.2$-$0.3 \citep{Tanaka:2013}; $0.0017$ for G76.9$+$1.0 \citep{Martin:2014}; 0.04, 0.4,0.005 for CTA1, G21.5$-$0.9 and G54.1$+$0.3 \citep{Torres:2014}; 0.55 for HESS J1825$-$137 \citep{Principe:2020}; 0.09 for CTB87 \citep{Gong:2025}).

Fig.~\ref{fig:maxEcfr} tells us that in 4 cases the sources are expected to produce emission up to energies either extremely close or below the threshold energy \BO{for a KM2A detection (25 TeV), corresponding to a minimum electron energy of $\sim 125$ TeV, as discussed in Sec.~\ref{sec:MinEneegyReq}}. In the case of Kes~75 and 3C58, which are well above this threshold, we can estimate the upper limit on $\eta_e$ assuming that the non-detection is due to lack of photons above the KM2A threshold: we obtain $\eta_e<0.05$ and $\eta_e<0.01$ for Kes~75 and 3C58 respectively.

%

\subsection{Magnetic properties of the sources}\label{sec:magnetic}

Once the association between a LHAASO source and a pulsar is established, one can check whether LHAASO data can be used to derive information on the properties of the putative PWN. 

The first useful insight that the detection of UHE emission provides is on the average magnetic field in the nebula, as already discussed by \cite{deona:2022} for the sources initially published by \cite{Cao_12sources:2021}. The ICS gamma-ray luminosity of a source can be written as $L_\gamma =W_{\rm el}/\tau_{\rm ICS}$, where $W_{\rm el}(E_e)$ is the energy in the form of sufficiently energetic electrons in the source and $\tau_{\rm ICS}(E_e)$ is the time-scale for ICS losses. On the other hand, we can express $W_{\rm el}(E_e)$ as the fraction $\gamma_{\rm eff}$ of pulsar wind luminosity converted into electrons times the timescale defined by energy losses: $W_{\rm el}(E_e)=\gamma_{\rm eff} \dot E \tau_{\rm loss}=$ where $\tau_\mathrm{loss}=[1/\tauICS(E_e) + 1/\tau_\mathrm{SYNC}(E_e,\,B)]^{-1}$ is the overall cooling time of a lepton of energy $E_e$ in the ambient field $B$.

We then find:
\begin{equation}\label{eq:gammae}
1>\gamma_\mathrm{eff} = \frac{L_\gamma}{\Edot} \left( 1+ \frac{\tau_\mathrm{ICS}(E_e)}{\tau_\mathrm{SYNC}(E_e,B)}\right),
\end{equation}
which directly provides an upper limit on the nebular magnetic field $B$.

\begin{figure}
\centering
\includegraphics[width=.42\textwidth]{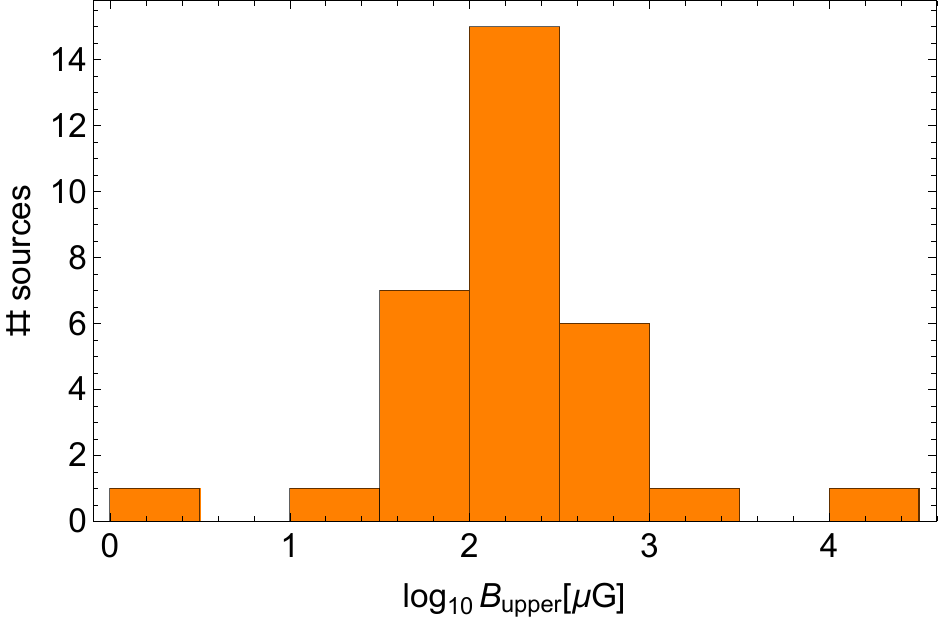}
\caption{Histogram of the upper limit values of the magnetic field intensity (in $\mu$G, scale in decimal logarithm), derived from Eq.~\ref{eq:gammae} for an electron energy $E_{e,\,\mathrm{max}}=214$ TeV. We did not include the second association for sources with ids. 10, 21 and 28 and all the sources with unknown distance (for a total of 32 sources).} 
\label{fig:hist_high}
\end{figure}

The results of this exercise for the associated sources can be seen in Fig.~\ref{fig:hist_high}.
The upper limit to the magnetic field is below 100$\,\mu$G for 13 systems, with 6 cases below 50$\,\mu$G (sources with ids. 6, 30, 45, 48 -- for which the upper limit is $2.6\,\mu$G --, 58 and 62). 
Sources with ids. 6 and 48 show a peculiar behavior, having a high lower limit in magnetization ($\sigma\gtrsim0.1$) and a low upper limit on the magnetic field (below 50$\,\mu$G, as we will see in the following). 

\begin{figure}
\centering
\includegraphics[width=.42\textwidth]{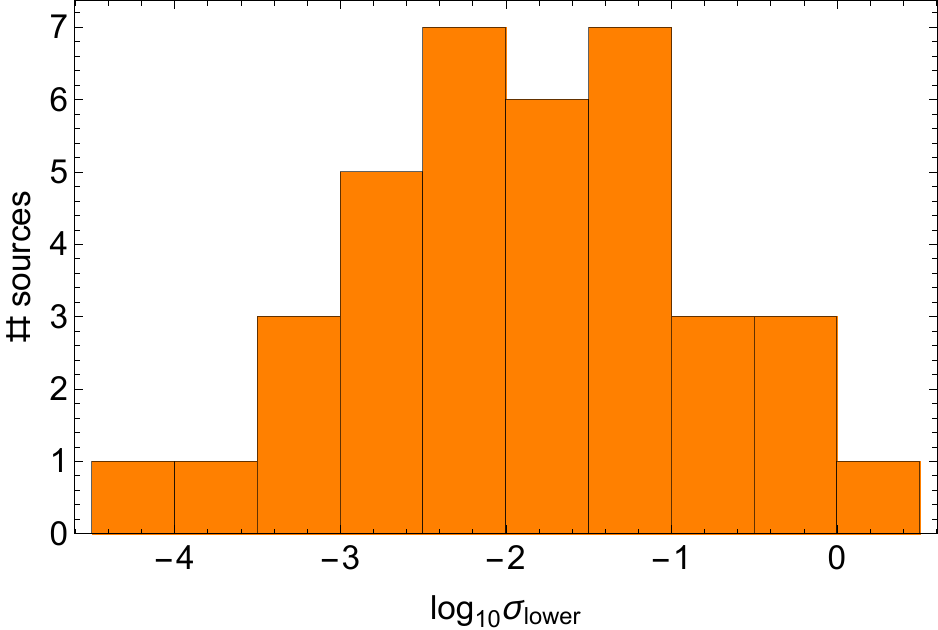}
\caption{Histogram of the lower limit values of the pulsar wind magnetization ($\sigma=B_w^2/(4 \pi \rho c^2 \Gamma_w^2)$). $\sigma_{\rm low}$ is computed based on Eq.~\ref{eq:eemax}, with $E_{e,\mathrm{max}}$ corresponding to the emission of 50 TeV photons, $\eta_e=1$ and $\dot E$ from Table \ref{tab:assoc}.
Here we have considered all the 38 entries of Table~\ref{tab:assoc} (removing the second association for ids. 10, 21 and 28).
}
\label{fig:hist_low}
\end{figure}

In addition to the average nebular magnetic field, UHE emission also allows us to constrain the pulsar magnetization (or $\sigma$ parameter, see e.g. \citealt{Amato:2019}), one of the most important properties of a PWN. This is defined as:\\
%
%
$\sigma=B_w^2/(4 \pi \rho c^2 \Gamma_w^2)$ where $\rho$ is the density of the plasma and $\Gamma_w$ the bulk Lorentz factor. The magnetization is connected with the pulsar luminosity as $\Edot = 4\pi \rho c^3 \Gamma_w^2 R^2 (1+\sigma)$ \citep[see e.g.\ ][]{K&C2:1984}, and to the parameter $\eta_B$, that we introduced in Sec.~\ref{sec:missing}, as $\sigma=\eta_B/(1-\eta_B)$.
One readily sees then that $\sigma$ can be directly constrained based on the energy of the highest energy photons. Assuming that these result from ICS on the CMB, a lower limit on the energy of the emitting electrons can be derived, and turned into a lower limit on $\eta_B$, based on Eq.~\ref{eq:eemax}, which is essentially the \textit{Hillas criterion} \citep{Hillas:1984} written for the particles accelerated at the pulsar wind termination shock. Since the LHAASO collaboration does not provide the maximum photon energy detected from individual sources in the catalogue, we use the conservative value of 50 TeV, which serves as reference energy for the KM2A spectra reported in LCAT24. This photon energy translates into an electron energy $E_\mathrm{e,\,max}\approx 214$ TeV, which we input in Eq.~\ref{eq:eemax} together with the pulsar $\dot E$ and $\eta_e=1$ to derive an absolute lower limit on $\sigma$ for each system, $\sigma_{\rm low}$. The distribution of $\sigma_{\rm low}$ is shown in Fig.~\ref{fig:hist_low}.

Interestingly, we find that for some sources (7) the lower limit for the magnetization is relatively large ($\gtrsim 0.1$) if compared with the values generally assumed in spectral models \citep[e.g.\ ][]{Torres:2014}. This happens in particular for sources with ids. 14, 15, 17, 18, 64, 67 and 69.

\subsection{Are there physical reasons to widen the search region?}\label{sub:widen}
It is worth considering whether there are physical mechanisms that can justify adopting a larger search radius for candidate pulsars around LHAASO sources, a strategy that would inherently increase the number of potential associations.
Potential physical drivers for these larger spatial offsets include the proper motion of the pulsar and the formation of extended diffusion halos around the pulsars.

The effect of the pulsar kick velocity becomes significant for pulsars with high proper motion,
as the pulsar can travel a substantial distance over the timescale $\tau=min(\tage,\tauICS)$, with $\tauICS$ the ICS cooling time of an electron with energy $\Eemin$ interacting with the CMB ($\tauICS=10^{12} [\Eemin/\mathrm{PeV}]^{0.7}\simeq 7.4\,$kyr) and $t_\mathrm{age}$ the pulsar age.
Since only a marginal number of ATNF pulsars (29) have $\tage < \tauICS$, we can generally assume $\tau\simeq\tau_{\mathrm{\,ICS}}$.
In this scenario, the effective search radius can be computed as: $\Rstar \simeq \tauICS \vpsr$, where $\vpsr$ is the transverse velocity derived from the ATNF catalog.

On the other hand, particle diffusion introduces an effective search radius around a candidate source defined as:
\begin{equation}   \label{eq:Rdiff}
    \Rstar \simeq \sqrt{4D \, \tauICS}\,,
\end{equation}
where $D$ is the diffusion coefficient.
For the diffusion coefficient $D$ we have considered two different possibilities: 
\begin{enumerate}
    \item Standard Galactic diffusion, with $D_{\mathrm{Gal}}\simeq 7\times 10^{29} \,[\Eemin/(100\,\mathrm{TeV})]^{1/3}$ cm$^2\,$s$^{-1}\simeq 10^{30}\,$ cm$^2\,$s$^{-1}$, giving: $\Rstar \simeq [4\,D_\mathrm{Gal} \tau_\mathrm{ICS}]^{1/2}\simeq 262$~pc.
    \item A reduced diffusion coefficient, to mimic the conditions deduced for TeV halos; more specifically we assume the diffusion coefficient derived for the Geminga halo \citep[e.g.\ ][]{Abeysekara:2017}:$D_{\mathrm{Geminga}}=3.2 \times 10^{27}$  cm$^2\,$s$^{-1}$, for which we get: $R^*\simeq[4\,D_\mathrm{Geminga} \tau_\mathrm{ICS}]^{1/2} \simeq18$~pc.
\end{enumerate}
To perform a preliminary search for eligible candidate associations, we select pulsars with sufficient spin-down luminosity $\Edot\geq \Emin$ that fall within an angular separation $\Delta_\theta \leq \Delta^*$  from a given LHAASO source.  Here, the angular search radius is defined as $\Delta^* = (\Rstar/d)\,(180^\circ/\pi)$, where $d$ is the pulsar distance. 

We first evaluate the impact of the pulsar motion, computed from the orthogonal components of the proper motion, as given in the ATNF (known for 227 pulsars above the luminosity threshold $\Emin$). As expected, this kinematic effect is the least significant of the two possible corrections, because producing a wide search region requires a very large velocity.
And indeed we only find one additional candidate association: PSR J0633$+$1746 with 1LHAASO~J0634$+$1741u (id. 17), for which $\Rstar = 1$~pc. This is the same association listed in Table~\ref{tab:assoc} and thus, considering the pulsar proper motion adds no new information. 
Consequently, it is pointless to proceed further with the statistical analysis of this effect.

Conversely, the diffusion of particles may play a significant role.
Considering Geminga-like diffusion leads only to two additional possible candidates:  PSR J1954$+$2836 for 1LHAASO~J1956$+$2921 (id. 57) and PSR J2032$+$4127 for 1LHAASO~J2031$+$4052u* (id. 68). 
In both cases the pulsar exhibits a stronger statistical association (lower $P_c$) with a different LHAASO source (id. 56 and 69 respectively); therefore the new possible matches are disregarded .

The situation is different if  we consider the standard Galactic diffusion.
Given the large value of $\Rstar$, the search region around each pulsar becomes extremely wide in this case. 
Consequently, most LHAASO sources end up with a high number of candidate associations. Among them, we always find the firm associations reported in Table~\ref{tab:assoc}, as expected. 

The interesting cases are those involving sources for which no pulsar association had previously been found. Within the large search radius, we now find some additional potential associations, but none of them is found to have sufficient statistical significance. We discuss the most interesting cases in Appendix \ref{app:galdiffa} and list them in Table~\ref{tab:galactic_diff_candidates}. However, our conclusion is that accounting for the most reasonable processes leading to a broadening of the search radius does not increase the number of associations. This does not exclude that the so far unassociated LHAASO sources might be related to undetected pulsars.

\section{Associations with undetected pulsars}\label{sec:synthetic}
The pulsar catalog is affected by observational limitations. A substantial fraction of the Galactic pulsar population remains undetected due to unfavorable beaming geometries (the radio emission does not intersect our line of sight), high dispersion measures, or $\gamma$-ray fluxes that fall below the sensitivity of present instruments.
Since this undetected fraction is expected to be significant \citep[see e.g.\ ][]{FGK:2006}, it is highly probable that a large number of LHAASO sources are associated with unseen pulsars.

A realistic way to investigate this possibility is to search for associations using synthetic Galactic populations. To this end, we employed a Monte Carlo technique to generate 400 realizations of the 
Galactic pulsar population. These synthetic populations are constructed using physically motivated parameters, which we detail in the following section.

\subsection{A synthetic pulsar population}\label{subsec:syntPSR}
We assume the same pulsar parameters at birth as in \citet{Watters&Romani:2011}, obtained to reproduce the observed $\gamma$-ray population, the most appropriate  to represent young pulsars.
The initial distribution of pulsar spin-down periods has an associated probability density function given by:
\begin{equation}\label{eq:p0}
    \mathcal{P}(P_0) \propto \exp{[(P_0-\langle P_0 \rangle)^2/(2\langle P_0 \rangle^2)]}\,,
\end{equation}
with $P_0$ the initial period, a mean value $\langle P_0 \rangle = 50$ ms and a spread equal to the mean.
The magnetic field is described by a log-normal distribution, with center $\log_{10}(B/\mathrm{G})=12.65$ and a logarithmic spread of 0.55.

We set the maximum age in our simulations to $10^6\,$yr, which provides a good estimate for the characteristic evolutionary timescale of a canonical pulsar. This limit is particularly appropriate here, as we focus on the subsample of the population whose present-day spin-down luminosity exceeds $\Emin$. Furthermore, excluding the single associated millisecond pulsar, all other candidate associations in our sample have ages below this threshold. We evolve the spin properties of each pulsar assuming a pure magnetic dipole spin-down model with a braking index of $n=3$. The final number of pulsars in the simulation ($\sim 17,000$) is dictated by the Galactic core-collapse supernova rate, which we set to 1 per 59 years \citep{Watters&Romani:2011}.
The birth locations of these simulated pulsars are sampled stochastically from a Galactic density distribution modeled with four logarithmic spiral arms, following \citet{FGK:2006}.

To meaningfully compare a synthetic population with the observed pulsar catalog, the mock sample must be appropriately filtered to mimic the primary observational biases affecting completeness.
First, the radio emission is highly collimated into a beam with a small opening angle, making it detectable only if it intersects the observer's line of sight. Second, the radio signal suffers from dispersion as it propagates through ionized interstellar matter, an effect quantified by the dispersion measure (DM).
We account for the geometric beaming effect in our synthetic populations following the approach of\citet{FGK:2006}. Namely, 
each pulsar is assigned a geometric detection probability, $f(P)$, which depends on the pulsar spin period $P$ according to \citep{Tauris_Manchester:1998}:
\begin{equation}
f(P)=0.09 \left[\,\log_{10}(P/s)-1\,\right]^2+0.03\,. 
\end{equation}
This function yields a detection probability of $39\%$ for $P=0.1\U{s}$, dropping to $12\%$ for $P=1\U{s}$. 
For context, the mean spin period of our 38 firmly associated pulsars is $0.14\U{s}$, corresponding to an average beaming fraction of roughly $34\%$.
Among our 38 associations, 22 involve radio pulsars, while the remaining 16 are detected exclusively in $\gamma$-rays.
This indicates that 22 out of the 75 KM2A sources are associated with radio pulsars, yielding an empirical beaming fraction of 29\%, if one assumes that all 75 sources are powered by a pulsar. 
For $\gamma$-ray pulsars, the beaming fraction is widely assumed to be $f_B\sim1$ (as discussed below); therefore, only the radio population
contribute to the pool of missing associations caused by unfavorable viewing geometries. 
Notably, this 29\% empirical value is in good agreement with the theoretical average estimated above.
Consequently, based solely on this geometric constraint, it is entirely plausible that almost all KM2A sources are associated with pulsars, and we are simply detecting the subset with favorable beam orientations.

To incorporate the dispersion measure (DM) into our simulations, we adopted \citet{Yao:2017} model for the Galactic free electron distribution\footnote{Software is freely available at \url{www.atnf.csiro.au/research/pulsar/ymw16}.}. For each simulated pulsar, we compute a DM value based on its Galactic position and distance from the Sun.
By comparing the cumulative DM distribution of the synthetic populations with that of the observed pulsars, we derived an empirical filtering function to account for DM--induced detectability limits. Although this data--driven procedure bypasses the complex physical modeling of intrinsic radio luminosities and signal propagation, it provides a highly effective and robust approximation.
Consequently, we can directly compare the expected number of detectable mock pulsars against the ATNF catalog subset that features: i) a measured DM, ii) $\dot{E}\gtrsim \Emin$, iii) an age below $10^6,$yr. The ATNF catalog contains 397 such pulsars. 
After applying our DM filter, the synthetic population is reduced to an average of 406 detectable pulsars, demonstrating excellent agreement with the observational data.
%

Another valuable consistency check involves the $\gamma$-ray emitting pulsars, which constitute a significant fraction of the population above our luminosity threshold. 
The Fermi collaboration \citep{Abdollahi:2022,Ballet:2023,Smith:2023} has reported $\sim340$ confirmed or candidate $\gamma$-ray pulsars.
The last update \citep{Ballet:2026}, additionally lists $\sim 310$ unclassified point-like sources, alongside a total of $\sim 2100$ unassociated sources. 
Among the firmly identified $\gamma$-ray pulsars, 135 exceed our $\Edot$ threshold.

Because $\gamma$-ray and radio pulses are generated by distinct physical mechanisms, the $\gamma$-ray beaming fraction is expected to be substantially larger than its radio counterpart. For simplicity, we assume a $\gamma$-ray beaming fraction of unity ($f_B = 1$). While this value is generally accepted to be of order one, adopting a smaller fraction \citep[as recently proposed by, e.g.,][]{Kalapotharakos:2023} would simply reduce the number of detectable $\gamma$-ray pulsars predicted by our model. 
We further filtered our synthetic pulsar populations by applying a detection threshold derived from the measured $\gamma$-ray flux distribution of identified pulsars \citep{Smith:2023}.  
This approach yields a mean of 435 detectable $\gamma$-ray pulsars in our mock populations, to be compared with the 128 confirmed $\gamma$-ray pulsars above our threshold \citep{Abdollahi:2022}. Given the substantial number of currently unidentified {\it Fermi}-LAT sources, we find our synthetic predictions to be highly compatible with current observational constraints.
We can therefore confidently conclude that our synthetic population provides a robust representation of the true Galactic pulsar population. Consequently, we can reliably use it to investigate potential associations between LHAASO sources and currently undetected pulsars.

\subsection{Synthetic associations}\label{sub:synthetic_associations}
Based on the statistical analysis presented in Sections~\ref{sec:method} and \ref{sec:Res_assoc}, approximately $12\%$ of the eligible candidates (pulsars with sufficient luminosity located within the LHAASO field of view) are firmly associated with a KM2A source. Naively extending this fraction to our synthetic population -- which yields a mean of 2794 candidate pulsars averaged over 400 iterations -- predicts roughly 335 matches.
However, as discussed in Sec.~\ref{sub:properties_assoc}, we expect LHAASO to detect only the closest of these systems. Filtering these synthetic matches according to the distance distribution of our firmly associated pulsars (Table~\ref{tab:assoc}) reduces this prediction to $171 \pm 18$ observable associations (mean and standard deviation across the 400 simulations). This estimate is entirely consistent, from a statistical point of view, with the possibility that all 75 LHAASO sources in the KM2A catalog are powered by pulsars.

Since the mock populations are, by construction, made of background pulsars randomly distributed throughout the Galaxy, applying the position-based statistical analysis used previously is unsuitable for determining associations. We therefore adopt a different approach: to evaluate the probability of a LHAASO source being associated with a pulsar, we rely on number counts of eligible candidates.
Specifically, across our ensemble of simulated Galactic distributions, we simply count the number of synthetic pulsars located within $0.5^\circ$ of each LHAASO source.

\begin{figure*}
\centering
\includegraphics[width=.95\textwidth]{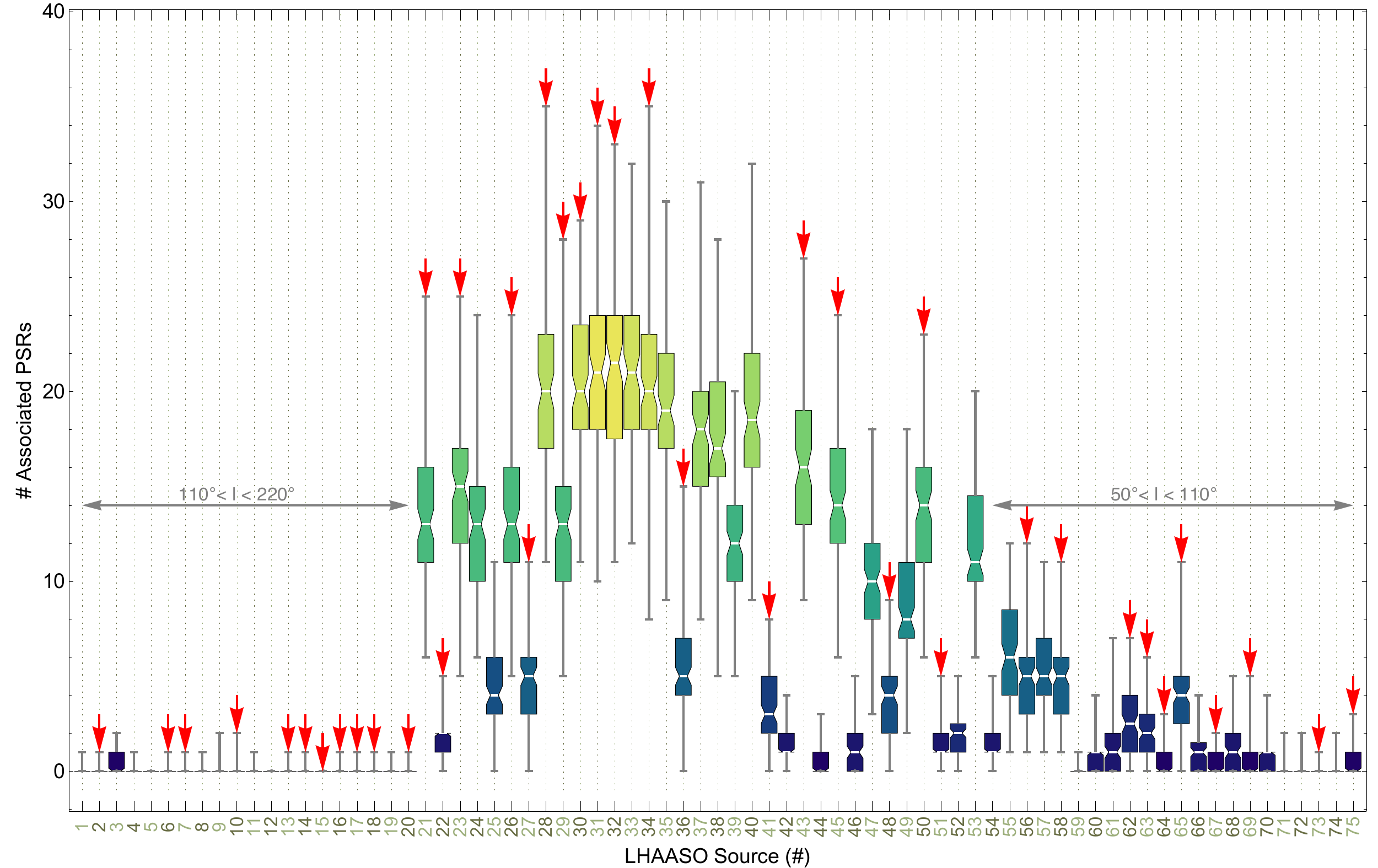}
\caption{Here we show a box-whisker plot of the number of synthetic pulsar candidates for each LHAASO KM2A source, identified by their id., as reported in Table \ref{tab:lhaaso_sources_LCAT24}. The search for candidates, i.e. angular separation $<0.5^\circ$, is done through all the 400 mock Galactic populations.
Each colored box shows the 75\% and 25\% quantiles (upper and lower face of the box, respectively), the median value (center of the box, identified by an horizontal white line) and the maximum and minimum number of candidates through error bars. Dashed vertical grid-lines are plotted to simplify the reading.
Red arrows identify the LHAASO sources with a physical association (with a real PSR). We also show the Galactic longitude of the sources with a low number of candidates, that are all located in regions far from the Galactic center.}
\label{fig:mockassoc}
\end{figure*}

The results of this analysis are shown in Fig.~\ref{fig:mockassoc}; for any LHAASO KM2A source, identified by its id.\ number as from Table~\ref{tab:lhaaso_sources_LCAT24} we report the mean number of candidates, 25\% and 75\% quantiles and minimum/maximum number of candidates as error bars.
%
Close to the Galactic center ($l\lesssim 40^\circ$), where the pulsar density is higher, it is common to find multiple candidate associations for a given LHAASO source. 
Conversely, there are several sources for which we find no candidates across most, if not all, simulations. These are preferentially located in the peripheral regions of the Galaxy, where the pulsar density is low.
At first glance, this result might seem surprising: based on the discussion in the previous section, one might expect a large number of potential candidates per source.
However, because the search requires a relatively tight spatial coincidence between the mock pulsar and the LHAASO source, the probability of finding a match is intrinsically limited. The number of pulsars in each simulated population is simply insufficient to densely sample all possible locations in the Galaxy, particularly in low-density zones. Overcoming this limitation would require generating an enormous number of random configurations, which is computationally prohibitive.
Notably, sources located far from the Galactic center are preferentially associated with real pulsars. This is because, in lower-density environments, the probability of a chance spatial coincidence between a background pulsar and a LHAASO source decreases significantly. In other words, statistically significant associations are much easier to establish in sparse regions than in crowded Galactic fields.

\section{Associations with {\it Fermi}-LAT sources}\label{sec:assoc_Fermi}
Finally, we search for possible associations with sources listed in the {\it Fermi}-LAT catalog, 4FGL \citep{Ballet:2023}, with particular attention to  those not coincident with a known pulsar.

In LCAT24, the collaboration identified
eight sources associated with a GeV source other than a pulsar, specifically:
\begin{enumerate}[label=\arabic*)]
    \item 1LHAASO~J0056$+$6346u, is an extended ($r_{39}\simeq 0.3^\circ$) source detected both by WCDA and KM2A, separated by $\sim 0.38^\circ$ from a pointlike unidentified GeV source (4FGL~J0057.9$+$6326).
    \item  1LHAASO~J0500$+$4454, only detected at lower (WCDA) energies, is at a distance $0.32^\circ$ from the unidentified GeV source 4FGL~J0501.7$+$4459.
    \item  1LHAASO~J1858$+$0330 is an extended source located in the Galactic plane region and only detected at lower (WCDA) energies. Due to its extension, the LHAASO collaboration excludes an extra-Galactic origin (and the association with an apparently close blazar) but rather suggest the association with an unidentified point-like GeV source (4FGL~J1858.0+0354), separated by $0.41^\circ$.
    \item  1LHAASO~J1902$+$0648 is a point-like source only detected at WCDA energies. The unidentified GeV source 4FGL~J1902.5$+$0654 is $0.12^\circ$ away.
    \item  1LHAASO~J1924$+$1609 is a very extended source ($r_{39}\gtrsim 1^\circ$) detected in both energy ranges. It has three possible GeV counterparts compatible with its extension, but the WCDA centroid is shifted by $\sim0.7^\circ$ with respect to the KM2A one, that is almost coincident ($0.1^\circ$ away) with the pulsar PSR J1921$+$1544.
    \item 1LHAASO~J1931$+$1653 is a point-like source, detected only at higher energies (KM2A). At $0.05^\circ$ distance there is the unidentified GeV source 4FGL~J1931.1+1656.
    %
    \item 1LHAASO~J2027$+$3657 is an extended source ($r_{39}=0.23^\circ$) only detected by KM2A. The pointlike GeV source 4FGL~J2026$+$3718c is located at separation of $0.5^\circ$.
    %
    \item 1LHAASO~J2047$+$4434 is a high energy extended source, with the indication of a weak WCDA component, with too low TS to be included in the catalog. It has the unidentified point-like GeV source 4FGL~J02049.3$+$4440c at a separation of $0.32^\circ$.  
\end{enumerate}

\noindent
In order to independently derive possible associations, we have adopted the same strategy drawn previously (Sec.~\ref{sec:method}): we used  $5^\circ\times20^\circ$ windows to estimate the local densities of {\it Fermi}-LAT sources, circles with $0.5^\circ$ radius for selecting candidate associations, and $0.01$ threshold probability to discriminate from chance associations. 
In this way we found in total 17 likely associations.
Out of them, 10 are with {\it Fermi}-LAT sources known to be pulsars and in all these cases we retrive the same association already listed in Table~\ref{tab:assoc} (namely for KM2A sources with ids.\ 2, 10, 13, 15, 17, 22, 56, 58, 65 and 75).
This small number, compared with the 38 derived from a comparison with the ATNF catalog, is a purely statistical effect: with the ATNF catalog we computed the probabilities using the density of only pulsars with $\Edot$ larger than that of the candidate. 
Instead, here we considered all the sources in the {\it Fermi}-LAT catalog, because we did not want to exclude a priori unidentified sources and sources different from pulsars, As a consequence,
also the chance probabilities are larger.

Regarding the candidate associations with GeV sources mentioned in LCAT24, we can only confirm one with statistical relevance (the sixth in the above list, with $\log_{10}P_c=-2.50$). Of the remaining, two are only in the WCDA catalog, while for the other five we find chance probabilities above the threshold for the association.

Instead, we found 5 additional associations: (a) 1LHAASO~J0428$+$5531 associated with 4FGL J0426.5$+$5434 ($\log_{10}P_c=-2.78$), a source of unknown nature, but possibly related to SNR G150.3+4.5; (b) 1LHAASO~J1848$-$0153u  associated with 4FGL J1848.1$-$0148c ($\log_{10}P_c=-2.62$), of unknown nature, although located in the complex star forming region W43 \citep{Yang:2020}; (c) 1LHAASO~J1931$+$1653 associated with 4FGL J1931.1$+$1656 ($\log_{10}P_c=-2.50$), of unknown nature; (d) 1LHAASO~J2031$+$4052u associated with 4FGL J2032.4+4056 ($\log_{10}P_c=-2.20$), corresponding to CYG~X-3, a high mass binary hosting a microquasar; (e) 1LHAASO~J2108$+$5153u associated with 4FGL J2108.0$+$5155 ($\log_{10}P_c=-2.57$), that has been speculated to be a microquasar \citep{Mahanta:2025}.
Cases d) and e) are particularly interesting, since the LHAASO source is associated with a Galactic object different from a pulsar. In all other cases, the candidate is either a SNR or is compatible with being a compact source, then possibly being an undetected pulsar.

\section{Conclusions}
\label{sec:discussion}
In this work we have investigated the origin of the LHAASO ultra-high-energy $\gamma$-ray sources through a comprehensive statistical analysis of their possible counterparts.

The results of our study show that a large fraction of LHAASO sources can be robustly associated with known pulsars. By applying an improved statistical method, we confirm all previously identified associations and identify additional significant candidates, bringing the total number of likely pulsar counterparts to a dominant fraction of the sample. These associations are further supported by multi-wavelength evidence, as many of the candidate pulsars coincide with known PWNe or SNRs. Only a limited number of sources show plausible associations with alternative classes of objects, such as microquasars, indicating that non-pulsar origins are rare.
We also show that enlarging the search region or accounting for additional physical effects, such as particle diffusion or pulsar proper motion, does not significantly increase the number of reliable associations.

Looking ahead, the upcoming generation of $\gamma$-ray observatories will substantially expand the catalog of established pulsar associations. Based on our considered energy thresholds of 125 TeV (365 TeV), we estimate that 483 (227) pulsars will be accessible to the Southern Wide-field $\gamma$-ray Observatory \citep{SWGOcoll:2025} and 439 (221) by the Cherenkov Telescope Array Observatory \citep{GPSpaper:2024}. The latter will be limited to lower energy (reaching $\sim 300\,$TeV), but with a much better spatial resolution, fundamental for the kind of analyses discussed in this manuscript. 
Crucially, both CTAO South and SWGO have a sky coverage that targets the Southern hemisphere, and then a minimal overlap with LHAASO.
This complementarity will guarantee the identification of an entirely new population of ultra-high-energy (UHE) sources associated with pulsars, which are currently inaccessible to Northern facilities.

To assess the nature of the remaining LHAASO sources without identified counterparts, we have extended our analysis to synthetic Galactic pulsar populations. By modeling both the intrinsic properties of pulsars and the main observational selection effects, we demonstrate that a substantial fraction of the Galactic pulsar population is expected to remain undetected. In particular, the limited beaming fraction of radio emission implies that only a minority of pulsars are observable along our line of sight, as well as the flux limits of present instruments in detecting the $\gamma$-ray beam, naturally leading to a significant population of unseen objects. Within this framework, the number and properties of the LHAASO sources without counterparts are consistent with being powered by such undetected pulsars.

Overall, our results strongly support a scenario in which pulsars constitute the dominant engine of the Galactic ultra-high-energy $\gamma$-ray sky, and possibly account for the entire population of LHAASO sources.



\begin{acknowledgements}
R. Bandiera and B. Olmi are grateful to Kaya Mori for insightful discussions and constructive comments that helped improve the quality of this manuscript.
This work has been partially funded by the European Union - Next Generation EU, through PRIN-MUR 2022TJW4EJ.
B. Olmi, E. Amato and R. Bandiera also acknowledge support from the Italian National Institute for Astrophysics with PRIN-INAF 2019 and INAF mini grant HYPNOTIC87A 2023.
\end{acknowledgements}

\bibliographystyle{aa}
\bibliography{biblio}

\begin{appendix}
\section{Associations with ATNF pulsars}\label{app:assoc_res}
\begin{table*}
  \caption{Results of the statistical association analysis (see Sec.~\ref{sec:method} and \ref{sec:Res_assoc}) between LHAASO KM2A sources in LCAT24 and ATNF pulsars. The description of the content of the Table is in the main text of this appendix.}
  \label{tab:assoc}
  \centering
  \fontsize{7}{8.5}\selectfont
  \renewcommand{\arraystretch}{1.25}
  
  \begin{tabularx}{\textwidth}{ l *{10}{c} X }
    \hline\hline
    \textbf{(id) LHAASO source} & $\mathbf{r_{39}}$ & \textbf{PSRs} & \textbf{PSRs in} & \textbf{Ass. PSR} & \!$\mathbf{l_{10}\Edot}$\! & $\mathbf{d}$ & $\mathbf{l_{10}(t_\mathrm{age})}$ & \!$\mathbf{l_{10} (P_c)}$\! & $\mathbf{\Delta_\theta}$ & \textbf{Associated Source} & \textbf{A} \\
    \textbf{(KM2A)} & ($^\circ$) & \textbf{in field} & $\mathbf{r_\mathrm{search}}$ & J-name & (erg/s) & (kpc) & (yr) & & ($^\circ$) & (name/type) & \textbf{y/n} \\
    \hline
    (2) 1LHAASO~J0007$+$7303u & 0.17 & 1 & 1 (1) & J0007$+$7303 & 35.65 & 1.40  & 4.14 & $-4.92$ & 0.048 & CTA~1 (PWN)  & \cmark \\
    (6) 1LHAASO~J0216$+$4237u & 0.13 & 2 & 1 (1) & J0218$+$4232$^\bullet$ & 35.39 & 3.15 & 8.68      & $-2.85$ & 0.33  & Binary System  & \cmark \\
    (7) 1LHAASO~J0249$+$6022 & 0.38 & 2 & 1 (1) & J0248$+$6021 & 35.33 & 2.00 & 4.80 & $-3.47$ & 0.15  & --  & \cmark \\
    \multirow{2}{*}{(10) 1LHAASO~J0359+5406} &\multirow{2}{*}{0.3} & \multirow{2}{*}{2} & \multirow{2}{*}{2 (2)} & J0359$+$5414 & 36.12 & - & 4.88 & $-3.80$ & 0.16  & Halo Cand. & \cmark \\
    & & & & J0358$+$5413 & 34.66 & 1.00 & 5.75 &$-3.37$ & 0.12  & BSPWN  & \xmark \\
    (13) 1LHAASO~J0534$+$2200u& 0.06&  3 & 1 (1)  & J0534$+$2200 & 38.65 & 2.00 & 3.10 & $-6.51$  & 0.033   &  Crab (PWN) & \cmark\\
    (14) 1LHAASO~J0542$+$2311u & 0.98 & 4 & 1 (1)  & J0543$+$2329 & 34.61 & 1.57 & 5.40 & $-2.31$  & 0.29   & \textit{--} & \cmark\\
    {(15) 1LHAASO~J0622$+$3754} & {0.46} & 1 & 1 (0)  & {J0622$+$3749} & {34.43} & - & {5.32} & $-3.88$  & {0.087}   & {Halo} & \cmark\\
    (16) 1LHAASO~J0631$+$1040 & 0.3 & 5 & 1 (1) & J0631$+$1036 & 35.23 & 2.10 & 4.65 &  $-3.36$  & 0.11   & --  & \cmark\\
    \multirow{2}{*}{(17) 1LHAASO~J0634$+$1741u}& \multirow{2}{*}{{0.89}}& \multirow{2}{*}{{3}} & \multirow{2}{*}{{1 (0)}}  & \multirow{2}{*}{{J0633$+$1746}} & \multirow{2}{*}{{34.51}} & \multirow{2}{*}{{0.19}} & \multirow{2}{*}{{5.53}} &  \multirow{2}{*}{$-3.15$}  & \multirow{2}{*}{0.12}   & {Geminga}& \multirow{2}{*}{\cmark} \\
    & & & &  & &  &  &  &  & {(PWN/Halo)}  &  \\
    (18) 1LHAASO~J0635$+$0619 & 0.6 & 5 & 1 (1)  & J0633$+$0632 & 35.08 & 1.36 & 4.77 & $-2.18$  & 0.39    & PWN & \cmark\\  
    \textit{(19$^\dagger$) 1LHAASO~J0703$+$1405} & \textit{1.88} & \textit{1} & \textit{1 (0)}  & \textit{J0659$+$1414} & \textit{34.57} & \textit{0.29} & \textit{5.05} & \textit{$-1.95$}  & \textit{0.86}   & \textit{PWN Cand.} & \xmark\\
    (20) 1LHAASO~J1740$+$0948u& 0.11 & 3 & 1 (1)  & J1740$+$1000 & 35.36 & 1.23 & 5.06 & $-3.06$  & 0.21   &  BSPWN  & \cmark\\
   \multirow{2}{*}{(21) 1LHAASO~J1809$-$1918u} & \multirow{2}{*}{0.22}& \multirow{2}{*}{38} & \multirow{2}{*}{2 (2)}  & J1809$-$1917 & 36.25 & 3.27 & 4.71 &  $-3.63 $ & 0.047  & PWN & \cmark\\ 
    & &  &  & J1811$-$1925 & 36.81 & 5 & 4.37 &  $-2.02$   & 0.48  & G11.2–0.3 & \xmark\\
    (22) 1LHAASO~J1813$-$1245& 0.31 & 30 & 1 (1)  & J1813$-$1246 & 36.79 & 2.64 & 4.64 &  $-4.83$  & 0.020    & --  & \cmark\\
    (23) 1LHAASO~J1814$-$1719u*& 0.27 & 47 & 1 (1)  & J1813$-$1749 & 37.75 & 6.15 & 3.75 &  $-3.70$  & 0.13  &  PWN Cand.  &  \xmark \\
    (26) 1LHAASO~J1825$-$1256u& 0.2 & 52 & 1 (1)  & J1826$-$1256 & 36.55 & 1.55 & 4.16 &  $-3.10$  & 0.093  &  Eel (PWN)  &  \cmark \\
    (27) 1LHAASO~J1825$-$1337u& 0.18 & 53 & 1 (1)  & J1826$-$1334 & 36.45 & 3.61 & 4.33 &  $-2.84$  & 0.11  & HESS~J1825-137  & \cmark \\
    \multirow{2}{*}{(28) 1LHAASO~J1831$-$1007u*} & \multirow{2}{*}{0.26} & \multirow{2}{*}{54} & \multirow{2}{*}{2 (2)}  & J1831$-$0952 & 36.03 & 3.68 & 5.11 &  $-2.80$ & 0.090  & Halo Cand. & \xmark\\ 
    &  & &  & J1831$-$0941 & 35.09 & 4.17 & 4.75 &  $-2.04$   & 0.14  & G20.0$+$0.0  & \xmark\\ 
    \textit{(29) 1LHAASO~J1831$-$1028} & \textit{0.94} & \textit{53} & \textit{7 (5)}  & \textit{J1833$-$1034} & \textit{37.53} & \textit{4.1} & \textit{3.69} & $-2.22$  & \textit{0.55}   & \textit{G21.5$-$0.9} & \xmark\\
    (30) 1LHAASO~J1834$-$0831 & 0.4 & 60 & 4 (1)  & J1833$-$0827 & 35.77 & 4.5 & 5.17 &  $-2.71$  & 0.082   &  -- & \xmark\\
    (31) 1LHAASO~J1837$-$0654u & 0.33 & 66 & 1 (1)  & J1838$-$0655 & 36.74 & 6.6 & 4.36 & $-2.39$  & 0.21   & PWN Cand. & \cmark\\
    (32) 1LHAASO~J1839$-$0548u & 0.22 & 68 & 4 (3)  & J1838$-$0537 & 36.76 & - & 3.71 & $-2.45$ & 0.20   & PWN Cand. & \cmark\\
    (34) 1LHAASO~J1843$-$0335u & 0.36 & 67 &  2 (1) &  J1844$-$0346& 36.63 & - & 4.06& $-2.04$  & 0.29   &  PWN Cand. & \xmark \\
    (36) 1LHAASO~J1848$-$0001u & 0.09 & 71 & 2 (1)  & J1849$-$0001 & 36.99 & - & 4.63 &  $-3.53$  & 0.066  &  G32.64+0.53 & \cmark \\
    (41) 1LHAASO~J1908$+$0615u & 0.36 & 62 & 3 (2) & J1907$+$0602 & 36.45 & 2.37 & 4.29 &  $-2.14$  & 0.23  & PWN Cand. &  \cmark \\
    %
  \textit{\color{red}(43) 1LHAASO~J1912$+$1014u} &  \textit{\color{red}0.5} &  \textit{\color{red}57} &  \textit{\color{red}3 (1)} & \textit{\color{red}J1913$+$1011} & \textit{\color{red}36.46} & \textit{\color{red}4.61} & \textit{\color{red}5.23} &  \textit{\color{red}$-1.94$}  & \textit{\color{red}0.31}  &  \textcolor{red}{--}  &  \textcolor{red}{\cmark} \\
    (45) 1LHAASO~J1914$+$1150u& 0.21 & 56 & 2 (1) & J1915$+$1150 & 35.73 & 14.0 &5.06&  $-2.68$  & 0.088  &  -- &  \cmark\\
    (48) 1LHAASO~J1924$+$1609 & {1.22} & {54} & {1 (0)}  & J1921$+$1544 & {34.12} & {9.04}  & {6.37} &  $-2.03$  & {0.088}  &  --  & \xmark\\
    (50) 1LHAASO~J1928$+$1746u & 0.16 & 45 & 1 (1) & J1928$+$1746 & 36.20 & 4.34  & 4.92&  $-2.76$  & 0.11  &  -- &  \cmark\\
    \textit{(51) 1LHAASO~J1929$+$1846u }& \textit{0.21} & \textit{39} & \textit{2 (1)}  & \textit{J1930$+$1852} & \textit{37.06} & \textit{7} & \textit{3.46} &  $\mathit{-2.03}$  & \textit{0.56}  & \textit{G54.1+0.3}  & \cmark \\
    (56) 1LHAASO~J1954$+$2836u & 0.12& 26 & 1 (1) & J1954$+$2836 & 36.02 & 1.96 & 4.84 &  $-4.18$  & 0.026  &  -- &  \cmark\\
    (58) 1LHAASO~J1959$+$2846u & 0.29& 25 & 1 (1) & J1958$+$2846 & 35.53 & 1.95 & 4.34 &  $-2.83$  & 0.10 & --  & \cmark\\
    \textit{\color{red}(61) 1LHAASO~J2005$+$3415} & \textit{\color{red}0.33} & \textit{\color{red}17} & \textit{\color{red}1  (1)} & \textit{\color{red}J2004$+$3429} & \textit{\color{red}35.77} & \textit{\color{red}10.8} & \textit{\color{red}4.27} &  $\mathit{\color{red}-1.30}$  & \textit{\color{red}0.8} &  \textcolor{red}{--} & \textcolor{red}{\cmark} \\
    (62) 1LHAASO~J2005$+$3050 & 0.27& 21 & 1 (1) & J2006$+$3102 & 35.35 & 6.03 & 5.02 &  $-2.23$  & 0.20 &  -- & \cmark \\
    \textit{(63) 1LHAASO~J2018$+$3643u} & \textit{0.24} & \textit{15} & \textit{3 (2)}  & \textit{J2016$+$3711} & \textit{37.34} & \textit{6.1$^\star$} & \textit{4.05} &  $\mathit{-2.41}$  & \textit{0.68}  & \textit{CTB\,87}  & \xmark \\
    \multirow{2}{*}{(64) 1LHAASO~J2020$+$4034} & \multirow{2}{*}{0.3} & \multirow{2}{*}{12} & \multirow{2}{*}{1 (1)}  & \multirow{2}{*}{J2021$+$4026} & \multirow{2}{*}{35.06} & \multirow{2}{*}{2.15} & \multirow{2}{*}{4.89} &  \multirow{2}{*}{$-2.72$ }  & \multirow{2}{*}{0.13}   & SNR~G78.2$+$2.1 & \multirow{2}{*}{\xmark} \\
    & & & &  & &  &  &  &  & $\gamma$-Cygni &   \\
    \multirow{2}{*}{(65) 1LHAASO~J2020$+$3649u}  & \multirow{2}{*}{0.12} & \multirow{2}{*}{13} & \multirow{2}{*}{1 (1)}  & \multirow{2}{*}{J2021$+$3651} & \multirow{2}{*}{36.53} & \multirow{2}{*}{1.8} & \multirow{2}{*}{4.23} &  \multirow{2}{*}{$-4.29$ }  & \multirow{2}{*}{0.046}   & Dragonfly & \multirow{2}{*}{\cmark} \\
    & & & &  & &  &  &  &  & (PWN) &   \\
    (67) 1LHAASO~J2028$+$3352& {1.7} & {3} & {1 (0)} & J2028$+$3332 & {34.54} & - & {5.76} &  $-2.21$ & {0.36}  & {Halo Cand.} & \cmark\\
    \multirow{2}{*}{(69) 1LHAASO~J2031$+$4127u} & \multirow{2}{*}{0.22}& \multirow{2}{*}{10} & \multirow{2}{*}{1 (1)}  & \multirow{2}{*}{J2032$+$4127} & \multirow{2}{*}{35.18} & \multirow{2}{*}{1.33}& \multirow{2}{*}{5.30} &  \multirow{2}{*}{$-3.31$}  & \multirow{2}{*}{0.079}   & Cygnus OB2& \multirow{2}{*}{\cmark} \\
    & & &  &  & &  &  &  &  & (Binary System) &   \\
    \multirow{2}{*}{(73) 1LHAASO~J2228$+$6100u} & \multirow{2}{*}{0.35}& \multirow{2}{*}{5} & \multirow{2}{*}{1 (1)}  & \multirow{2}{*}{J2229$+$6114} & \multirow{2}{*}{37.35} & \multirow{2}{*}{3.00}& \multirow{2}{*}{4.02} &  \multirow{2}{*}{$-3.73$}  & \multirow{2}{*}{0.27}   & Boomerang& \multirow{2}{*}{\cmark} \\
    & & &  &  & &  &  &  &  & (PWN) &   \\
    (75) 1LHAASO~J2238$+$5900 & 0.43& 6 & 1 (1)  & J2238$+$5903 & 35.95 & 2.83 &4.42 &  $-3.89$  &0.073   &  -- &  \cmark\\ 
    \hline
    \multicolumn{12}{l}{
      \begin{minipage}{\textwidth}
        \vspace{0.15cm} 
        \textit{Notes:}\\
         \textsuperscript{$\bullet$} This pulsar is a millisecond, with $P=2.3\times 10^{-3}$ s. This is the unique ms PSR associated with a LHAASO source in the analysis. \\
         \textsuperscript{$\dagger$} This case have been taken into consideration even if $\log_{10}P_c\simeq -2$ and $\Delta_\theta>0.5^\circ$ since the pulsar is well included in the LHAASO source extension. \\
        \textsuperscript{$\star$} In this case we report the distance calculated from the extinction-distance relation for CTB 87 \citet{Kothes:2003} to which the PSR has been recently associated \citet{Liu:2024} instead of the one reported in the ATNF catalog, which is much larger (13.3~kpc).
      \end{minipage}
    } \\
  \end{tabularx}
\end{table*}
%
Here we report the detailed results of our statistical analysis for the associations of LHAASO KM2A sources with pulsars of the ATNF catalog. The methodology and results are discussed in Sections \ref{sec:method} and \ref{sec:Res_assoc}.
We only remind that to claim an association the chance probability must satisfy: $P_c\leq 10^{-2}$.
Table \ref{tab:assoc} lists the results and some useful parameters of both the pulsar and the LHAASO source. In particular the columns, from left to right, provide:
\begin{itemize}
\item name of the LHAASO KM2A source and identification number (id.), as from LCAT24. We recall that the star symbol in the name refers to doubtful merged sources, while the u at the end of the name stands for source showing a consistent emission above 100 TeV (with test statistics TS>20).
\item LHAASO source extension ($r_{39}$, from LCAT24); 
\item number of pulsars with $\dot{E}\geq \Emin$ in the selected field of $|b-b_c|<2.5^\circ$, $|l-l_c|<10^\circ$; 
\item number of pulsars with  $\Edot \geq\Emin$ ($\Edot \geq\Emin^{100\mathrm{TeV}}$)  within the chosen search radius $r_\mathrm{search}$. As discussed in the main text (see Sec.~\ref{sec:method}) we generally assume a search radius $r_\mathrm{search}=0.5^\circ$, but we also repeated the analysis using a larger radius of $1^\circ$ to include promising cases with an angular separation between the pulsar and the LHAASO source center slightly larger than 0.5$^\circ$, or cases with $r_{39}>0.5^\circ$; 
\item PSR j-name from the ATNF catalog; 
\item base-ten logarithm of $\Edot$ (ATNF);
\item PSR distance in kpc (ATNF); 
\item base-ten logarithm of the PSR age (yr); 
\item base-ten logarithm of the chance probability $P_c$; 
\item angular separation between the PSR and the LHAASO source; 
\item type and name of the extended source associated with the PSR -- if any -- from the TeVCat catalog (\url{tevcat2.tevcat.org}) or from the literature for X-ray - {\it Chandra} - or HE $\gamma$-ray - {\it Fermi} - data; 
\item whether the same association is reported (yes=\cmark) or not (no=\xmark) in LCAT24.
\end{itemize}
Using the procedure described in the main text, we identified 38 associations between a KM2A LHAASO source and a pulsar from the ATNF catalog, of which 3 associations (reported with italic font) have been found slightly relaxing the standard requirements, leading to a good probability of not being random. 
These are marked with italic font and are LHAASO ids.\ 29, 51 and 63, having a separation between the LHAASO source and the pulsar slightly larger than the search radius (but lower than 1 degree). 
We also report (in italic font and red color) two cases with $P_c>0.01$, that of the LHAASO source with ids.\ 43 and 61, since these are instead reported as associations in LCAT24.
\section{Inverse Poisson problem}
\label{app:reversePoisson}
Let us consider a number of events (in our specific case of detected pulsars) following a Poisson statistics with average $\lambda$, so that:
\begin{equation}
    P(n|\lambda)=\frac{\lambda^n\,e^{-\lambda}}{n!}.
\end{equation}
The inverse problem occurs when we know just one instance of $n$, and from that we aim at deriving the probability distribution of the ``true average'' $\lambda$.
This is a classical case in which the Bayesian statistics has to be applied.
The inverse distribution, namely that for $\lambda$ given a value of $n$, can be expressed as:
\begin{equation}
    P(\lambda |n)=\frac{P(n|\lambda)\pi(\lambda)}{P(n)},
\end{equation}
where $\pi(\lambda)$ is the so-called ``prior probability'', and $P(n)$, used as a normalization, is:
\begin{equation}
    P(n)=\int_0^\infty P(n|\lambda)\pi(\lambda)\,d\lambda.
\end{equation}
The solution depends on the choice of $\pi(\lambda)$, which is unfortunately not unique. 

Here we will consider two different priors. The first one is the so-called Jeffreys prior, $\pi(\lambda)=\lambda^{-1/2}$ \citep{Jeffreys:1946}, which is especially suited for cases of Poisson statistics; it is also called ``non-informative'' prior. The second one is the "uniform" prior, namely $\pi(\lambda)=1$ up to a maximum value $L\rs{max}$.

In the former case the probability density distribution for the ``true average'' is:
\begin{equation}
    P(\lambda |n)=\frac{\lambda^{n-1/2}\,e^{-\lambda}}{\Gamma(n+1/2)},
\end{equation}
from which the integrated probability (from $\lambda=0$):
\begin{equation}
    I\!\!P(\lambda |n)=1-\frac{\Gamma(n+1/2,\lambda)}{\Gamma(n+1/2)}.
\end{equation}
In the latter case, instead, for very large $L\rs{max}$ values:
\begin{equation}
    P(\lambda |n)=\frac{\lambda^n\,e^{-\lambda}}{\Gamma(n+1)},
\end{equation}
from which:
\begin{equation}
    I\!\!P(\lambda |n)=1-\frac{\Gamma(n+1,\lambda)}{\Gamma(n+1)}.
\end{equation}
Using the integrated probabilities, one can estimate the equivalent "1-$\sigma$" confidence levels, namely those in which the integrated probability ranges from 0.159 to 0.841.
\begin{table}[ht]
\caption{List of the 1-$\sigma$ uncertainties on the average number of counts $\lambda$, for different values of the measured counts ($n$), using two different recipes for the prior.}
\label{tab:BayesianUncertainties}
\centering
\begin{tabular}{c c c c c c c}
\hline\hline
& \multicolumn{3}{c}{Jeffreys prior} & \multicolumn{3}{c}{Uniform prior} \\
\cline{2-4} \cline{5-7} 
$n$ & $\lambda(-1\sigma)$ & $\lambda(+1\sigma)$ & Ratio & $\lambda(-1\sigma)$ & $\lambda(+1\sigma)$ & Ratio \\
\hline
0  & 0.02 &  0.99 & 49.59 & 0.17 &  1.84 & 10.66 \\
1  & 0.42 &  2.59 &  6.22 & 0.71 &  3.30 &  4.66 \\
2  & 1.03 &  3.98 &  3.87 & 1.37 &  4.64 &  3.39 \\
3  & 1.72 &  5.28 &  3.07 & 2.09 &  5.92 &  2.84 \\
4  & 2.46 &  6.54 &  2.66 & 2.84 &  7.16 &  2.52 \\
5  & 3.23 &  7.77 &  2.41 & 3.62 &  8.38 &  2.32 \\
6  & 4.02 &  8.99 &  2.24 & 4.42 &  9.58 &  2.17 \\
7  & 4.82 & 10.18 &  2.11 & 5.23 & 10.77 &  2.06 \\
8  & 5.64 & 11.36 &  2.01 & 6.06 & 11.95 &  1.97 \\
9  & 6.47 & 12.53 &  1.94 & 6.89 & 13.11 &  1.90 \\
10 & 7.31 & 13.69 &  1.87 & 7.73 & 14.27 &  1.84 \\
\hline
\end{tabular}
\tablefoot{
  Columns labelled ``Ratio'' show the $\lambda(+1\sigma)/\lambda(-1\sigma)$ values. Even though the quantitative differences between the two choices of prior are evident, the general message is clear: for counts equal to zero or 1, the uncertainty is huge; for 3 counts, the ratio is still around 3; while counts of at least 8 are required to have a ratio lower than 2.
}
\end{table}
Table~\ref{tab:BayesianUncertainties} shows the, unless the number of counts is large, the uncertainty on the derived `true'' counts is really huge.

\section{Other possible associations}\label{app:galdiffa}
In this section, we present a list of candidate pulsars for LHAASO sources that remained unassociated following our formal statistical procedure. For this search, we restrict the sample to pulsars with a spin-down luminosity exceeding $\Emin$ and an age below $10^7\,$yr. 
We only consider those pulsar at an angular distance from a LHAASO source of $\Delta_\theta\leq 10^\circ$, or at a maximum projected distance (on the plane of the sky) of $3\times R_\mathrm{Geminga}\simeq 53\,$pc, with
$R_\mathrm{Geminga}$ being the diffusion radius around the pulsar, for a Geminga-like diffusion coefficient.
Our results are listed in Table \ref{tab:galactic_diff_candidates}.

In several instances, we identify a pulsar in close angular proximity to a LHAASO source, in some cases even within $r_{39}$. 
However, because these alignments occur in highly crowded Galactic regions, their local background density penalized the association probability, pushing it below our strict acceptance threshold and causing them to be rejected in the primary analysis (we report the value of $P_c$ in the last column, for completeness).
Interestingly, two LHAASO sources share PSR J2030$+$4415 as a candidate associated pulsar. This object is a bow-shock PWN exhibiting an elongated X-ray tail misaligned with the pulsar's proper motion \citep{deVries-J2030:2022}, providing evidence for the efficient escape of high-energy particles \citep{Olmi_Bucciantini:2019c,Olmi:2024}. However, since the X-ray tail points in the opposite direction of both LHAASO sources, a physical connection between them is unlikely.
Additionally, 1LHAASO~J2031$+$4052u* based on the statistical analysis performed on the {\it Fermi}-LAT sources (see Section \ref{sec:assoc_Fermi}, is associated with a micro-quasar.

If one relaxes the above constraints, the list of potential candidates increases substantially.
However, even when assuming standard Galactic diffusion, a physical connection between sources separated by larger distances than those listed in Table \ref{tab:galactic_diff_candidates} seems unlikely.
\begin{table*}
\caption{List of non-associated LHAASO sources and their closest PSRs with $\dot{E}\geq\Emin$, a maximum angular separation of $\Delta_\theta=10^\circ$ and a maximum projected separation of $R_\mathrm{sep}=3\times R_\mathrm{Geminga}$, with $R_\mathrm{Geminga}\simeq 18\,$pc the diffusion radius around the pulsar, considering a Geminga-like reduced diffusion coefficient.}
\label{tab:galactic_diff_candidates}
\centering

\begin{tabular}{l c c c c c c c c }
\hline\hline
& LHAASO Name & PSR Name & $\log_{10}(\Edot)$ & $d$ & $\Delta_\theta$ & $R_\mathrm{sep}$ & $\log_{10}(\tage)$ & $\log_{10} P_c$\\ 
id. & & & (erg\,s$^{-1}$) & (kpc) & $(\circ)$ & (pc) & (yr)  & \\
\hline
%
24 & 1LHAASO~J1814$-$1636u & J1741$-$2054 & 33.98 & 0.3 & 8.89 & 46.4 & 5.59 & 0.0\\
%
%
%
33 & 1LHAASO~J1841$-$0519& J1841$-$0524	& 35.00	& 4.13 &0.30 & 21.8 & 4.48 & -1.32\\
 &     & J1840$-$0445 & 33.77 & 4.56 & 0.48 & 38.0 & 5.77 & -0.47\\
37 & 1LHAASO~J1850$-$0004u* & J1852$+$0018g & 34.51	& 5.25 & 0.44 & 40.4 & 5.27 & -0.73\\
&  & J1853$-$0004 & 35.32 & 5.34 & 0.45 & 42.5 & 5.45 & -1.04\\
&  & J1849$-$0014g & 33.76 & 4.88 & 0.55 & 46.9 & 5.66 & -0.33\\
38 & 1LHAASO~J1852$-$0050u* & J1853$+$0056	& 34.60	& 3.84 & 0.31 & 20.5 & 5.31 & -1.07\\
&  & J1852$+$0018 & 34.52 & 5.25 & 0.53 & 48.4 & 5.27 & -0.33\\
&  & J1851$+$0118 & 33.86 & 5.66 & 0.49 & 48.9 & 5.02 & -0.43\\
%
39 & 1LHAASO~J1857$+$0203u & J1857$+$0143 & 35.65 & 4.57 & 0.33 & 26.4 & 4.85 & -1.44 \\
  &  & J1857$+$0212	& 34.34 & 0.16 & 1.87 & 22.4 & 5.21 & -1.51\\
  &  & J1856$+$0113& 35.63 & 3.3 & 0.90 & 52.0 & 4.31 & -0.60\\  
53 & 1LHAASO~J1937$+$2128 & J1938$+$2213	& 35.57 & 3.46 & 0.77 & 46.6 & 4.79 & -0.97\\
 %
60 & 1LHAASO~J2002$+$3244u & J2002$+$3217	& 34.07 & 6.45 & 0.36 & 40.4 & 5.02 & -1.34\\
68 & 1LHAASO~J2031$+$4052u & J2030$+$4415& 34.34 & 0.72 & 3.39 & 42.6 & 5.74 & -0.06\\ 
70 & 1LHAASO~J2047$+$4434 & J2030$+$4415& 34.34 & 0.72 & 3.02 & 37.9 & 5.74 & -0.07\\ 
\hline
\end{tabular}
\end{table*}

\section{List of KM2A sources from LCAT24}\label{app:lhaasocat}
For simplicity we report here the complete list of the 75 LHAASO sources in the KM2A catalog of LCAT24, toghether with their position (in Galactic coordinates) and  $\gamma$-ray extension ($r_{39}$). In the first column each source is identified by a number, used in the main text for a direct association.

\begin{table*}[!h]
\caption{List of LHAASO KM2A sources as from LCAT24, with Galactic coordinates ($l$, $b$) and angular extension $r_{39}$.}
\label{tab:lhaaso_sources_LCAT24}
\centering
\fontsize{8}{8}\selectfont
\setlength{\tabcolsep}{5pt}
\renewcommand{\arraystretch}{1.1}

\begin{tabular}{clccc|clccc}
\toprule
id. & name & $l$ & $b$ & $r_{39}$ & 
id. & name & $l$ & $b$ & $r_{39}$ \\
 &  & $(^\circ)$ & $(^\circ)$ & $(^\circ)$ &
 &  & $(^\circ)$ & $(^\circ)$ & $(^\circ)$ \\
 & & & & \\
\midrule

1 & \text{1LHAASO$~$J0007+5659u} & 116.941 & -5.35907 & 0.18 &
39 & \text{1LHAASO$~$J1857+0203u} & 35.4586 & -0.413093 & 0.28 \\

2 & \text{1LHAASO$~$J0007+7303u} & 119.707 & 10.473 & 0.17 &
40 & \text{1LHAASO$~$J1858+0330} & 36.8444 & 0.0624811 & 0.43 \\

3 & \text{1LHAASO$~$J0056+6346u} & 123.48 & 0.903535 & 0.24 &
41 & \text{1LHAASO$~$J1908+0615u} & 40.412 & -0.855221 & 0.36 \\

4 & \text{1LHAASO$~$J0206+4302u} & 137.275 & -17.713 & 0.27 &
42 & \text{1LHAASO$~$J1910+0516*} & 39.7712 & -1.74824 & 0.3 \\

5 & \text{1LHAASO$~$J0212+4254u} & 138.277 & -17.5473 & 0.31 &
43 & \text{1LHAASO$~$J1912+1014u} & 44.7801 & -0.0623797 & 0.5 \\

6 & \text{1LHAASO$~$J0216+4237u} & 139.166 & -17.5477 & 0.13 &
44 & \text{1LHAASO$~$J1913+0501} & 39.885 & -2.5086 & 0.1 \\

7 & \text{1LHAASO$~$J0249+6022} & 137.037 & 0.774094 & 0.38 &
45 & \text{1LHAASO$~$J1914+1150u} & 46.1263 & 0.255913 & 0.21 \\

8 & \text{1LHAASO$~$J0339+5307} & 146.582 & -1.86137 & 0.22 &
46 & \text{1LHAASO$~$J1919+1556} & 50.2198 & 1.26244 & 0.44 \\

9 & \text{1LHAASO$~$J0343+5254u*} & 147.195 & -1.67587 & 0.2 &
47 & \text{1LHAASO$~$J1922+1403} & 49.0447 & -0.4029 & 0.1 \\

10 & \text{1LHAASO$~$J0359+5406} & 148.293 & 0.740633 & 0.3 &
48 & \text{1LHAASO$~$J1924+1609} & 50.3645 & 0.522043 & 1.22 \\

11 & \text{1LHAASO$~$J0428+5531*} & 150.836 & 3.86152 & 0.32 &
49 & \text{1LHAASO$~$J1928+1813u} & 53.2816 & 0.420712 & 0.63 \\

12 & \text{1LHAASO$~$J0534+3533} & 173.098 & 1.46303 & 0.36 &
50 & \text{1LHAASO$~$J1928+1746u} & 53.0284 & 0.174706 & 0.16 \\

13 & \text{1LHAASO$~$J0534+2200u} & 184.524 & -5.78878 & 0.06 &
51 & \text{1LHAASO$~$J1929+1846u*} & 53.9182 & 0.799084 & 0.21 \\

14 & \text{1LHAASO$~$J0542+2311u} & 184.567 & -3.5302 & 0.98 &
52 & \text{1LHAASO$~$J1931+1653} & 52.4434 & -0.819246 & 0.1 \\

15 & \text{1LHAASO$~$J0622+3754} & 175.789 & 10.9613 & 0.46 &
53 & \text{1LHAASO$~$J1937+2128} & 57.1494 & 0.13856 & 1.43 \\

16 & \text{1LHAASO$~$J0631+1040} & 201.129 & 0.391871 & 0.3 &
54 & \text{1LHAASO$~$J1945+2424*} & 60.7328 & -1.10025 & 0.36 \\

17 & \text{1LHAASO$~$J0634+1741u} & 195.247 & 4.3092 & 0.89 &
55 & \text{1LHAASO$~$J1951+2608} & 62.8488 & -0.394788 & 1. \\

18 & \text{1LHAASO$~$J0635+0619} & 205.431 & -0.742661 & 0.6 &
56 & \text{1LHAASO$~$J1954+2836u} & 65.2293 & 0.398467 & 0.12 \\

19 & \text{1LHAASO$~$J0703+1405} & 201.612 & 8.96413 & 1.88 &
57 & \text{1LHAASO$~$J1956+2921} & 65.6346 & 0.346102 & 0.78 \\

20 & \text{1LHAASO$~$J1740+0948u} & 33.7909 & 20.2555 & 0.11 &
58 & \text{1LHAASO$~$J1959+2846u} & 65.9441 & -0.429596 & 0.29 \\

21 & \text{1LHAASO$~$J1809-1918u} & 11.0664 & 0.118466 & 0.22 &
59 & \text{1LHAASO$~$J1959+1129u} & 51.1017 & -9.41518 & 0.21 \\

22 & \text{1LHAASO$~$J1813-1245} & 17.2639 & 2.44304 & 0.31 &
60 & \text{1LHAASO$~$J2002+3244u} & 69.5954 & 1.00732 & 0.08 \\

23 & \text{1LHAASO$~$J1814-1719u*} & 12.7083 & 0.058351 & 0.27 &
61 & \text{1LHAASO$~$J2005+3415*} & 71.1761 & 0.810526 & 0.33 \\

24 & \text{1LHAASO$~$J1814-1636u} & 14.0292 & 0.28858 & 0.68 &
62 & \text{1LHAASO$~$J2005+3050} & 68.4675 & -0.559286 & 0.27 \\

25 & \text{1LHAASO$~$J1825-1418} & 17.4908 & -0.625476 & 0.81 &
63 & \text{1LHAASO$~$J2018+3643u} & 74.8316 & 0.447846 & 0.24 \\

26 & \text{1LHAASO$~$J1825-1256u} & 18.5144 & -0.293871 & 0.2 &
64 & \text{1LHAASO$~$J2020+4034} & 78.1364 & 2.18953 & 0.3 \\

27 & \text{1LHAASO$~$J1825-1337u} & 17.9086 & -0.624462 & 0.18 &
65 & \text{1LHAASO$~$J2020+3649u} & 75.1768 & 0.121229 & 0.12 \\

28 & \text{1LHAASO$~$J1831-1007u*} & 21.8923 & -0.0380961 & 0.26 &
66 & \text{1LHAASO$~$J2027+3657} & 76.0422 & -0.883615 & 0.38 \\

29 & \text{1LHAASO$~$J1831-1028} & 21.3297 & -0.364974 & 0.94 &
67 & \text{1LHAASO$~$J2028+3352} & 73.7037 & -2.8924 & 1.7 \\

30 & \text{1LHAASO$~$J1834-0831} & 23.4657 & 0.0798949 & 0.4 &
68 & \text{1LHAASO$~$J2031+4052u*} & 79.7975 & 0.634101 & 0.08 \\

31 & \text{1LHAASO$~$J1837-0654u} & 25.212 & 0.0137911 & 0.33 &
69 & \text{1LHAASO$~$J2031+4127u} & 80.18 & 1.09303 & 0.22 \\

32 & \text{1LHAASO$~$J1839-0548u} & 26.3638 & 0.0717378 & 0.22 &
70 & \text{1LHAASO$~$J2047+4434} & 84.4222 & 0.69585 & 0.42 \\

33 & \text{1LHAASO$~$J1841-0519} & 27.0709 & -0.0341349 & 0.62 &
71 & \text{1LHAASO$~$J2108+5153u} & 92.2196 & 2.85668 & 0.19 \\

34 & \text{1LHAASO$~$J1843-0335u} & 28.8396 & 0.0907925 & 0.36 &
72 & \text{1LHAASO$~$J2200+5643u} & 101.051 & 1.31189 & 0.54 \\

35 & \text{1LHAASO$~$J1848-0153u} & 30.965 & -0.0647826 & 0.56 &
73 & \text{1LHAASO$~$J2228+6100u} & 106.416 & 2.81303 & 0.35 \\

36 & \text{1LHAASO$~$J1848-0001u} & 32.6088 & 0.586704 & 0.09 &
74 & \text{1LHAASO$~$J2229+5927u} & 106.037 & 1.34846 & 1.74 \\

37 & \text{1LHAASO$~$J1850-0004u*} & 32.8835 & -0.0590832 & 0.21 &
75 & \text{1LHAASO$~$J2238+5900} & 106.497 & 0.448315 & 0.43 \\

38 & \text{1LHAASO$~$J1852+0050u*} & 33.7892 & 0.168975 & 0.85 &
 &  &  &  &  \\

\bottomrule
\end{tabular}
\end{table*}

\end{appendix}

%
\end{document}